\documentclass[11pt,a4paper]{article}
\pdfoutput=1
\usepackage{jheppub}
\usepackage{amsmath}
\usepackage{epsfig}
\usepackage{amssymb}
\usepackage{graphics}
\usepackage[active]{srcltx}
\usepackage{epstopdf}
\usepackage{pdfsync}
\usepackage{shuffle}
\usepackage{slashed}
\usepackage{soul}

\usepackage{tikz}
\usepackage{pgfplots}
\pgfplotsset{compat=1.18}
\usetikzlibrary{decorations.pathmorphing}
\usetikzlibrary{arrows.meta}

\title{Five-loop Renormalization of the Two-dimensional Nonlinear Sigma Model}
\author[a]{Rijun Huang}
\author[b]{, Qingjun Jin}
\author[c]{, Yi Li}
\author[d,e]{and Zhi-Feng Liu}

\affiliation[a]{School of Physics and Technology, Nanjing Normal University, No.1 Wenyuan Road, Nanjing 210046, P.R.China}
\affiliation[b]{Graduate School of China Academy of Engineering Physics, No. 10 Xibeiwang East Road, Haidian District, Beijing, 100193, P.R.China}
\affiliation[c]{School of Physics, Hubei University, No.368 Youyi Road, Wuhan 430062, P.R.China}
\affiliation[d]{Interdisciplinary Center for Theoretical Study, University of Science and Technology of China, Hefei, Anhui 230026, P.R.China}
\affiliation[e]{Peng Huanwu Center for Fundamental Theory, Hefei, Anhui 230026, P.R.China}

\emailAdd{huang@njnu.edu.cn}
\emailAdd{qjin@gscaep.ac.cn}
\emailAdd{yili@hubu.edu.cn}
\emailAdd{zfliu1013@ustc.edu.cn}

\abstract{We compute the five-loop beta function and anomalous dimensions of the fundamental field and rank-$Q$ traceless symmetric tensor operators in the two-dimensional $O(N)$ nonlinear sigma model. The computation is performed perturbatively by massive vacuum bubble method, with the five-loop massive vacuum integrals evaluated by AMFlow algorithm. We apply variational perturbation theory to estimate the three-dimensional scaling dimensions of the field, the rank-2 and rank-4 operators, and compare them with five-loop results for the quartic scalar theory at Wilson-Fisher fixed point. These results extend the perturbative input beyond four loops and provide new tests of the relation between the $2+\varepsilon$ and $4-\varepsilon$ descriptions of $O(N)$ criticality, including operator sectors that govern symmetry breaking perturbations. After nearly four decades stuck at four-loop perturbative results, our five-loop calculation marks an exciting new advance toward precise perturbative corrections.}


\preprint{ICTS/PCFT-26-99}

\begin{document}

\maketitle \flushbottom

\section{Introduction}
\label{sec:introduction}

The $O(N)$ nonlinear sigma model (NLSM) provides a direct link between the renormalization of interacting fields and the critical behaviors of systems. Its unit-vector field describes orientational fluctuations, making the model a natural continuum description of spin systems near their lower critical dimension \cite{Polyakov:1975rr,Brezin:1975sq,Brezin:1976qa,Bardeen:1976zh}. The two-dimensional theory is asymptotically free for $N>2$. In $d=2+\varepsilon$, the competition between the classical scaling of the coupling and quantum corrections produces a perturbative critical point, which gives access to critical phenomena around two dimensions, complementing the Wilson-Fisher expansion of the quartic scalar theory about four dimensions \cite{Wilson:1971dc,Wilson:1973jj}. The same symmetry also organizes the Ising, XY, and Heisenberg cases at $N=1,2,3$ in statistical applications \cite{Zinn-Justin2007Book}. The broader role of sigma models in particle physics and string theory \cite{Gell-Mann:1960mvl,Callan:1985ia,Osborn:1988hd} further motivates the development of methods for their ultraviolet (UV) renormalization.

A central focus in NLSM research lies in understanding their renormalization behaviors. The beta function determines the running coupling and the perturbative fixed point, while scaling dimensions determine the decay of critical correlation functions and the relevance of perturbations. In particular, traceless symmetric tensors of rank-2 and rank-4 probe quadratic and quartic anisotropies of the order parameter \cite{Pelissetto:2000ek}. The rank-4 sector includes perturbations with cubic symmetry, whose importance for the stability of the three-dimensional Heisenberg fixed point has also been established by the conformal bootstrap \cite{Chester:2020iyt}. Recent five-loop work in general $\phi^4$ theories shows how such operator data can be used to map low-lying Conformal Field Theory (CFT) spectra and guide bootstrap comparisons \cite{Henriksson:2025vyi}. Computing these operator families at higher loop orders therefore provides information beyond the fundamental field exponent and makes contact with measurable crossover behavior and the stability of critical points. The relation between the NLSM critical point and the Wilson-Fisher $O(N)$ CFT is of particular interest. The widely accepted paradigm points out that the $O(N)$ NLSM belongs to the same universality class as the $O(N)$ linear sigma model, which has long been supported by symmetry arguments, large-$N$ expansions and the conventional picture of $O(N)$ criticality \cite{Moshe:2003xn,Fei:2014yja,Fei:2014xta,Henriksson:2022rnm}. Recently, different opinion about the smooth continuation between these two fixed point families has been proposed \cite{DeCesare:2025ukl,DeCesare:2026dwm}, challenging our understanding of $O(N)$ universality conjecture. Their argument concerns a protected closed $(N-1)$-form operator of dimension $N-1$ in the perturbative NLSM, with no corresponding protected operator in the Wilson-Fisher spectrum, and the possibility of lifting this protection through multiplet recombination. This structural question is distinct from the numerical accuracy of a particular resummation. Therefore, in order to test the large-$N$ results, and to verify the $O(N)$ universality class of NLSM and quartic scalar theory, it is desirable to compute these scaling dimensions to five-loop order or higher to obtain more conclusive evidence.

We restrict our study on the bosonic $O(N)$ NLSM, with a spherical target space and the two-derivative metric action. Perturbative renormalization at low loop orders was developed in \cite{Brezin:1976ap,Hikami:1977vr}, with extensions to other symmetric spaces, {\sl e.g.}, ${\rm Sp}(N),U(N)$, in \cite{Brezin:1980ms,Hikami:1980hi,Hof:1986mu,Wegner:1987gu,Wegner:1987av}. The four-loop continuum results \cite{Bernreuther:1986js,Wegner:1989ss} have remained the standard input for this model, alongside subsequent critical and lattice analyses \cite{Belitz:1992fb,Caracciolo:1995bc,Shin:1998bh,Alles:1999fh,Caracciolo:2000td,Veretin:2013bua}. In particular, the historical four-loop beta function used information from the $1/N$ expansion to fix an undetermined coefficient \cite{Bernreuther:1986js}. A direct calculation at the next loop order is valuable both for improving the perturbative series and for testing its large-$N$ behavior independently. In this study, we push the frontier perturbative record of NLSM renormalization to the five-loop order. We obtain the five-loop beta function and the anomalous dimensions of the fundamental field and the rank-$Q$ traceless symmetric  operators from Feynman diagrams. The calculation combines the massive vacuum bubble method \cite{Misiak:1994zw,Chetyrkin:1997fm}, Integration-By-Parts (IBP) reduction, high precision evaluation with \texttt{AMFlow} \cite{Liu:2017jxz,Liu:2021wks,Liu:2022tji,Liu:2022mfb,Liu:2022chg,Huang:2026rjb}, and analytic reconstruction from integer relations. We then use variational perturbation theory to compare three-dimensional scaling dimensions across loop orders and with the quartic scalar theory. Our result and its relying computation methods provide further insights for the discussions of various physics phenomena related to NLSM. 

This paper is organized as follows. In \S\ref{sec:theory}, we present the definition of the model, its renormalization, and the considered composite operators. In \S\ref{sec:method}, we apply the massive vacuum bubble method and {\verb!AMFlow!} package to the renormalization computations. In \S\ref{sec:result}, the five-loop renormalization group functions are presented. With these analytic results, in \S\ref{sec:critical} we develop the fixed point analysis and interpret the numerical comparisons. Conclusion and discussion are provided in \S\ref{sec:conclusion}.

\section{Model and its renormalization}
\label{sec:theory}

We consider the $O(N)$ NLSM in two-dimensional Euclidean space, and regulate its UV divergences in $D=2-2\epsilon$ dimension, within the modified minimal subtraction $\overline{\mbox{MS}}$ scheme \cite{tHooft:1973mfk}. The bare Lagrangian under consideration is 
\begin{equation}
\mathcal{L}=\frac{1}{2g_0}\partial_{\mu}\vec{n}_{0}\cdot\partial^{\mu}\vec{n}_{0}~,
\end{equation}
where $g_0$ is the bare coupling and the $N$ component field satisfies $\vec{n}_0\cdot \vec{n}_0=1$. Following \cite{Brezin:1976ap}, we solve this constraint in terms of $N-1$ coordinates $\pi_i$ as
\begin{equation}
\vec{n}_0:=\left(\pi_{_01},\pi_{_02},\ldots,\pi_{_0N-1},\sqrt{1-\pi_{_0}^2}\right)
=\left(\sqrt{Z}\pi_{1},\sqrt{Z}\pi_2,\ldots,\sqrt{Z}\pi_{N-1},\sqrt{1-Z\pi^2}\right)~,
\end{equation}
in which the field $\pi_i$ is related to the bare field $\pi_{_0i}$ via $Z$-factor as $\pi_{_0i}=Z^{\frac{1}{2}}\pi_{i}$. To regulate infrared (IR) divergences before expanding in external momentum, a source $h_0$ for the last component of $\vec{n}_0$ is introduced into the Lagrangian as,
\begin{eqnarray}
\mathcal{L}=\frac{Z}{2g_0}\partial_{\mu}\pi_{i}\partial^{\mu}\pi_{i}
+\frac{Z^2}{8g_0}\frac{\partial_{\mu}\pi^2\partial^{\mu}\pi^2}{1-Z\pi^2}
-\frac{h_0}{g_0}\sqrt{1-Z\pi^2}~,
\end{eqnarray}
with bare and renormalized couplings related by \cite{Caracciolo:2000td}
\begin{equation}
g_0=Z_g g\tilde{\mu}^{2\epsilon}~~~,~~~h_0=\frac{Z_g h}{\sqrt{Z}}~,
\end{equation}
where $\mu$ is the scale parameter and $Z_g$ is the renormalization factor associated with coupling $g$. This form is required because the source enters as $h_0 n_{0N}/g_0$, so $Z_g$ cancels the coupling renormalization while $Z^{-1/2}$ compensates the field normalization of the constrained component and makes the source insertion finite. The source $h$ is an auxiliary IR regulator, and the propagators have a common mass squared $h_0$. The regulator makes the massless UV problem suitable for vacuum integral methods and is removed after the UV counterterms have been fixed.

The coupling and field renormalization factors can both be determined from the one-Particle-Irreducible (1PI) two-point function, and for our purpose we adopt the massive vacuum bubble method \cite{Misiak:1994zw,Chetyrkin:1997fm}. The integrand of corresponding correlation function can be expressed as
\begin{equation}
\langle\pi_{i}\pi_{j}\rangle^{{\tiny\mbox{1PI}}}=Z\langle\pi_{_0i}\pi_{_0j}\rangle^{{\tiny\mbox{1PI}}}
:=\delta_{ij}ZG(h_0,g_0; \ell_a,p)~,
\end{equation}
where $G$ denotes the bare two-point integrand, $\ell_a$ are the loop momenta, and $p$ is the external momentum. Performing a Taylor expansion around $p=0$ gives
\begin{equation}\label{eqn:g2-expand}
G(h_0,g_0; \ell_a,p)=G\Bigr|_{p=0}
+\frac{p^2}{2D}\frac{\partial^2G}{\partial p^{\mu}\partial p_{\mu}}\Bigr|_{p=0}+\cdots~,
\end{equation}
where $D$ is the space-time dimension, and the omitted terms are of higher orders in $p^2$. This expansion sets external momentum to zero, generating equal-mass vacuum integrals with mass $h_0$. Since the renormalized two-point function is UV finite, and each $p^2$ expansion term in eqn.(\ref{eqn:g2-expand}) is independent to each other, hence the UV finiteness condition can be applied independently to all orders of $p^2$. For instance, after integration and substitution of the renormalized parameters, at the $\mathcal{O}(p^0)$ and $\mathcal{O}(p^2)$ orders we get
\begin{equation}
ZG\Bigr|_{p=0}=\text{UV finite}~~~,~~~ 
\frac{Z}{2D}\frac{\partial^2G}{\partial p^{\mu}\partial p_{\mu}}\Bigr|_{p=0}=\text{UV finite}~.
\end{equation}
These two conditions determine $Z$-factors from massive vacuum integrals.

For the momentum-independent term, dimensional analysis fixes the mass dependence of each complete $L$-loop contribution. After factoring out $Zh_0/g_0$, the loop expansion is in powers of $g_0h_0^{-\epsilon}$, as 
\begin{equation}
ZG\Bigr|_{p=0}=-\frac{Zh_0}{g_0}+\frac{Zh_0}{g_0}\sum_{L=1}^{\infty}\left(g_0h_0^{-\epsilon}\right)^LG^{{\tiny \mbox{L-loop}}}(\epsilon,p=0)~,\label{eqn:p0-term}
\end{equation}
here $G^{{\tiny \mbox{L-loop}}}(\epsilon,p=0)$ is the dimensionless coefficient obtained from the $L$-loop vacuum integrals. Using
\begin{equation}
\frac{Zh_0}{g_0}=\sqrt{Z}\frac{h}{\tilde{\mu}^{2\epsilon}g}~,
\end{equation}
the cancellation of UV poles in eqn.(\ref{eqn:p0-term}) fixes $Z^{\frac{1}{2}}$. Similarly, the $p^2$ coefficient fixes $Z/g_0$ and hence $Z_g$. Their scale dependence then yields the field anomalous dimension and beta function.

In this study we also consider the traceless symmetric rank-$Q$ tensor operator, defined as
\begin{equation}
(\phi^Q)_{a_1\cdots a_Q}:=\phi_{a_1}\cdots \phi_{a_Q}-\text{trace terms}~,
\end{equation}
where $a_i$ are internal $O(N)$ vector indices. The $(N,\ldots, N)$ component of the $\phi^Q$ tensor operator is nothing but the classical Gegenbauer polynomial of variable $\sigma:=\sqrt{1-\pi^2}$ \cite{Brezin:1976ap,Brezin:1976an},
\begin{equation}
(\phi^Q)_{N,\cdots, N}~\propto ~\Theta_Q:= C_Q^{\frac{N}{2}-1}(\sigma)~.
\end{equation}
The corresponding renormalized operator is $\Theta_Q^{\tiny\mbox{ren}}=Z_{\phi^Q}C_Q^{\frac{N}{2}-1}\Bigl(\sqrt{1-Z\pi^2}\Bigr)$. Its vacuum expectation value (VEV) determines the multiplicative renormalization factor without external operator legs. By examining the structure of Feynman diagrams, we find that the VEV has the structure
\begin{equation}\label{eqn:phiQ-anomalous}
\Bigl\langle \Theta_Q^R\Bigr\rangle=Z_{\phi^Q}+Z_{\phi^Q}\sum_{L=1}^{\infty}(g_0h_0^{-\epsilon})^LI_Q^{\tiny\mbox{L-loop}}(\epsilon)~.
\end{equation}
The UV poles of this VEV fix $Z_{\phi^Q}$. The same vacuum integral framework therefore determines the anomalous dimensions for general $Q$.

\section{Five-loop massive bubble integrals}
\label{sec:method}

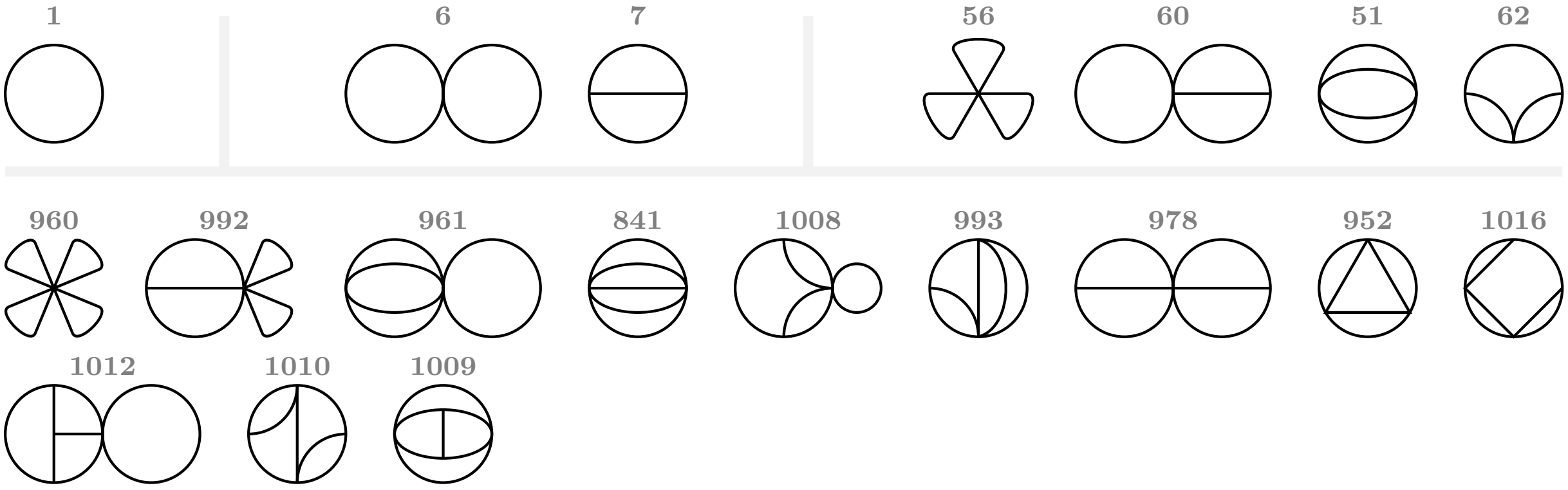
\begin{figure}
\centering
\begin{tikzpicture}
  \draw [line width=3, lightgray!20] (1.75,-0.8)--(1.75,0.8) (7.75,-0.8)--(7.75,0.8) (-0.5,-0.8)--(15.5,-0.8);
  \node [gray] at (0,0.8) {\bf \scriptsize 1};  
  \node [] at (0,0){
  \begin{tikzpicture}
    \draw [thick] (0,0) circle [radius=0.5];
  \end{tikzpicture}};
  \node [gray] at (4,0.8) {\bf \scriptsize 6};  
  \node [] at (4,0){
  \begin{tikzpicture}
    \draw [thick] (0,0) circle [radius=0.5] (1,0) circle [radius=0.5];
  \end{tikzpicture}};
  \node [gray] at (6,0.8) {\bf \scriptsize 7};  
  \node [] at (6,0){
  \begin{tikzpicture}
    \draw [thick] (0,0) circle [radius=0.5];
    \draw [thick] (-0.5,0)--(0.5,0);
  \end{tikzpicture}};
  \node [gray] at (9.5,0.8) {\bf \scriptsize 56};  
  \node [] at (9.5,0){
  \begin{tikzpicture}
    \draw [thick] (0,0)--(0.25,0.433) to [out=60,in=120] (-0.25,0.433)--(0,0);
    \draw [thick] (0,0)--(-0.5,0) to [out=180,in=240] (-0.25,-0.433)--(0,0);
    \draw [thick] (0,0)--(0.25,-0.433) to [out=300,in=0] (0.5,0)--(0,0);
  \end{tikzpicture}};  
  \node [gray] at (11.5,0.8) {\bf \scriptsize 60};  
  \node [] at (11.5,0){
  \begin{tikzpicture}
    \draw [thick] (0,0) circle [radius=0.5] (1,0) circle [radius=0.5];
    \draw [thick] (0.5,0)--(1.5,0);
  \end{tikzpicture}};
  \node [gray] at (13.5,0.8) {\bf \scriptsize 51}; 
  \node [] at (13.5,0){
  \begin{tikzpicture}
    \draw [thick] (0,0) circle [radius=0.5];
    \draw [thick] (0,0) ellipse [x radius=0.5, y radius=0.25];
  \end{tikzpicture}};
    \node [gray] at (15,0.8) {\bf \scriptsize 62};
    \node [] at (15,0) {
    \begin{tikzpicture}
     \draw [thick] (0,0) circle [radius=0.5];
     \draw [thick] (-0.5,0) to [out=0,in=90] (0,-0.5);
     \draw [thick] (0,-0.5) to [out=90,in=180] (0.5,0);
    \end{tikzpicture}};
    \node [gray] at (0,-1.3) {\bf \scriptsize 960};
    \node [] at (0,-2) {
    \begin{tikzpicture}
     \draw [thick] (0,0)--(0.462,0.191) to [out=22.5,in=67.5] (0.191,0.462)--(0,0);
     \draw [thick] (0,0)--(-0.191,0.462) to [out=112.5,in=157.5] (-0.462,0.191)--(0,0);
     \draw [thick] (0,0)--(-0.462,-0.191) to [out=202.5,in=247.5] (-0.191,-0.462)--(0,0);
     \draw [thick] (0,0)--(0.191,-0.462) to [out=292.5,in=337.5] (0.462,-0.191)--(0,0);
    \end{tikzpicture}};
    \node [gray] at (1.75,-1.3) {\bf \scriptsize 992};
    \node [] at (1.75,-2) {
    \begin{tikzpicture}
     \draw [thick] (-0.5,0) circle [radius=0.5];
     \draw [thick] (-1,0)--(0,0);
     \draw [thick] (0,0)--(0.462,0.191) to [out=22.5,in=67.5] (0.191,0.462)--(0,0);
     \draw [thick] (0,0)--(0.191,-0.462) to [out=292.5,in=337.5] (0.462,-0.191)--(0,0);
    \end{tikzpicture}};
  \node [gray] at (4,-1.3) {\bf \scriptsize 961};  
  \node [] at (4,-2){
  \begin{tikzpicture}
    \draw [thick] (0,0) circle [radius=0.5] (1,0) circle [radius=0.5];
    \draw [thick] (0,0) ellipse [x radius=0.5, y radius=0.25];
  \end{tikzpicture}};
    \node [gray] at (6,-1.3) {\bf \scriptsize 841};  
  \node [] at (6,-2){
  \begin{tikzpicture}
    \draw [thick] (0,0) circle [radius=0.5];
    \draw [thick] (0,0) ellipse [x radius=0.5, y radius=0.25];
    \draw [thick] (0.5,0)--(-0.5,0);
  \end{tikzpicture}};
    \node [gray] at (7.75,-1.3) {\bf \scriptsize 1008};
    \node [] at (7.75,-2) {
    \begin{tikzpicture}
     \draw [thick] (0,0) circle [radius=0.5] (0.75,0) circle [radius=0.25];
     \draw [thick] (0,0.5) to [out=270,in=180] (0.5,0);
     \draw [thick] (0,-0.5) to [out=90,in=180] (0.5,0);
     \end{tikzpicture}};
    \node [gray] at (9.5,-1.3) {\bf \scriptsize 993};
    \node [] at (9.5,-2) {
    \begin{tikzpicture}
     \draw [thick] (0,0) circle [radius=0.5];
     \draw [thick] (-0.5,0) to [out=0,in=90] (0,-0.5);
     \draw [thick] (0,0.5) to [out=345,in=15] (0,-0.5);
     \draw [thick] (0,0.5)--(0,-0.5);    
    \end{tikzpicture}};
    \node [gray] at (11.5,-1.3) {\bf \scriptsize 978};  
  \node [] at (11.5,-2){
  \begin{tikzpicture}
    \draw [thick] (0,0) circle [radius=0.5] (1,0) circle [radius=0.5];
    \draw [thick] (-0.5,0)--(1.5,0);
  \end{tikzpicture}};
    \node [gray] at (13.5,-1.3) {\bf \scriptsize 952};  
  \node [] at (13.5,-2){
  \begin{tikzpicture}
    \draw [thick] (0,0) circle [radius=0.5];
    \draw [thick] (0,0.5)--(-0.433,-0.25)--(0.433,-0.25)--(0,0.5);
  \end{tikzpicture}};
    \node [gray] at (15,-1.3) {\bf \scriptsize 1016};  
  \node [] at (15,-2){
  \begin{tikzpicture}
    \draw [thick] (0,0) circle [radius=0.5];
    \draw [thick] (0,0.5)--(-0.5,0)--(0,-0.5)--(0.5,0);
  \end{tikzpicture}};
    \node [gray] at (0.5,-2.8) {\bf \scriptsize 1012}; 
  \node [] at (0.5,-3.5){
  \begin{tikzpicture}
    \draw [thick] (0,0) circle [radius=0.5] (1,0) circle [radius=0.5];
    \draw [thick] (0,0)--(0.5,0) (0,0.5)--(0,-0.5);
  \end{tikzpicture}};
    \node [gray] at (2.5,-2.8) {\bf \scriptsize 1010}; 
    \node [] at (2.5,-3.5) {
    \begin{tikzpicture}
     \draw [thick] (0,0) circle [radius=0.5];
     \draw [thick] (-0.5,0) to [out=0,in=270] (0,0.5);
     \draw [thick] (0,-0.5) to [out=90,in=180] (0.5,0);
     \draw [thick] (0,0.5)--(0,-0.5);
    \end{tikzpicture}};
    \node [gray] at (4,-2.8) {\bf \scriptsize 1009};   
  \node [] at (4,-3.5){
  \begin{tikzpicture}
    \draw [thick] (0,0) circle [radius=0.5];
    \draw [thick] (0,0) ellipse [x radius=0.5, y radius=0.25];
    \draw [thick] (0,0.25)--(0,-0.25);
  \end{tikzpicture}};
\end{tikzpicture}
\caption{Vacuum topologies through four loops contributing to NLSM renormalization, grouped by the number of loops from one to four.}\label{fig:upto-4loop}
\end{figure}

\begin{figure}
\centering
\begin{tikzpicture}
    \draw [line width=3, lightgray!20] (2,-0.8)--(2,0.8) (-0.5,-0.8)--(15.5,-0.8) (-0.5,-2.8)--(15.5,-2.8) (-0.5,-6.3)--(15.5,-6.3);
    \node [gray] at (0,0.8) {\bf \scriptsize 31744};
    \node [] at (0,0) {
    \begin{tikzpicture}
     \draw [thick] (0,0)--(0.25,0.433) to [out=60,in=120] (-0.25,0.433)--(0,0);
     \draw [thick] (0,0)--(-0.335,0.372) to [out=132,in=192] (-0.489,-0.104)--(0,0);
     \draw [thick] (0,0)--(-0.458,-0.203) to [out=204,in=264] (-0.052,-0.497)--(0,0);
     \draw [thick] (0,0)--(0.052,-0.492) to [out=276,in=336] (0.457,-0.203)--(0,0);
     \draw [thick] (0,0)--(0.489,-0.104) to [out=348,in=48] (0.335,0.372)--(0,0);                    
    \end{tikzpicture}};
    \node [gray] at (4.5,0.8) {\bf \scriptsize 32256};
    \node [] at (4.5,0) {
    \begin{tikzpicture}
     \draw [thick] (-0.5,0) circle [radius=0.5] (-1.25,0) circle [radius=0.25];
     \draw [thick] (-1,0)--(0,0);
     \draw [thick] (0,0)--(0.129,-0.483) to [out=285,in=345] (0.483,-0.129)--(0,0);
     \draw [thick] (0,0)--(0.483,0.129) to [out=15,in=75] (0.129,0.483)--(0,0);
    \end{tikzpicture}};
    \node [gray] at (7,0.8) {\bf \scriptsize 31746};
    \node [] at (7,0) {
    \begin{tikzpicture}
     \draw [thick] (0,0) circle [radius=0.5] (-0.75,0) circle [radius=0.25] (0.75,0) circle [radius=0.25];
     \draw [thick] (0,0) ellipse [x radius=0.5,y radius=0.25];
    \end{tikzpicture}};
    \node [gray] at (9.25,0.8) {\bf \scriptsize 29702};
    \node [] at (9.25,0) {
    \begin{tikzpicture}
     \draw [thick] (0,0) circle [radius=0.5] (-0.75,0) circle [radius=0.25];
     \draw [thick] (0,0) ellipse [x radius=0.5,y radius=0.25];
     \draw [thick] (-0.5,0)--(0.5,0);
    \end{tikzpicture}};
    \node [gray] at (11,0.8) {\bf \scriptsize 28686};
    \node [] at (11,0) {
    \begin{tikzpicture}
     \draw [thick] (0,0) circle [radius=0.5];
     \draw [thick] (0,0) ellipse [x radius=0.5,y radius=0.35] (0,0) ellipse [x radius=0.5,y radius=0.15];
    \end{tikzpicture}};
    \node [gray] at (0.5,-1.3) {\bf \scriptsize 32512};
    \node [] at (0.5,-2) {
    \begin{tikzpicture}
     \draw [thick] (0,0) circle [radius=0.5] (-0.75,0) circle [radius=0.25] (0.75,0) circle [radius=0.25];
     \draw [thick] (-0.5,0) to [out=0,in=90] (0,-0.5);
     \draw [thick] (0,-0.5) to [out=90,in=180] (0.5,0);
    \end{tikzpicture}};
    \node [gray] at (3.25,-1.3) {\bf \scriptsize 32288};
    \node [] at (3.25,-2) {
    \begin{tikzpicture}
     \draw [thick] (0,0) circle [radius=0.5] (-1,0) circle [radius=0.5] (0.75,0) circle [radius=0.25];
     \draw [thick] (-1.5,0)--(0.5,0);
    \end{tikzpicture}};
    \node [gray] at (5.75,-1.3) {\bf \scriptsize 32258};
    \node [] at (5.75,-2) {
    \begin{tikzpicture}
     \draw [thick] (0,0) circle [radius=0.5] (-0.75,0) circle [radius=0.25];
     \draw [thick] (-0.5,0) to [out=0,in=90] (0,-0.5);
     \draw [thick] (0,0.5) to [out=345,in=15] (0,-0.5);
     \draw [thick] (0,0.5)--(0,-0.5);    
    \end{tikzpicture}};
    \node [gray] at (8,-1.3) {\bf \scriptsize 31754};
    \node [] at (8,-2) {
    \begin{tikzpicture}
     \draw [thick] (0,0) circle [radius=0.5] (-1,0) circle [radius=0.5];
     \draw [thick] (0,0) ellipse [x radius=0.5, y radius=0.25];
     \draw [thick] (-1.5,0)--(-0.5,0);
    \end{tikzpicture}};
    \node [gray] at (10.25,-1.3) {\bf \scriptsize 30872};
    \node [] at (10.25,-2) {
    \begin{tikzpicture}
     \draw [thick] (0,0) circle [radius=0.5] (0.75,0) circle [radius=0.25];
     \draw [thick] (0.5,0)--(-0.25,0.433)--(-0.25,-0.433)--(0.5,0);
    \end{tikzpicture}};
    \node [gray] at (12,-1.3) {\bf \scriptsize 30858};
    \node [] at (12,-2) {
    \begin{tikzpicture}
     \draw [thick] (0,0) circle [radius=0.5];
     \draw [thick] (-0.5,0) to [out=0,in=90] (0,-0.5);
     \draw [thick] (-0.5,0) to [out=0,in=270] (0,0.5);
     \draw [thick] (0,0.5)--(-0.5,0)--(0,-0.5);
    \end{tikzpicture}};
    \node [gray] at (13.5,-1.3) {\bf \scriptsize 30214};
    \node [] at (13.5,-2) {
    \begin{tikzpicture}
     \draw [thick] (0,0) circle [radius=0.5];
     \draw [thick] (-0.5,0) to [out=0,in=90] (0,-0.5);
     \draw [thick] (0,0.5) to [out=345,in=15] (0,-0.5);
     \draw [thick] (0,0.5) to [out=300,in=60] (0,-0.5);   
     \draw [thick] (0,0.5)--(0,-0.5);    
    \end{tikzpicture}};
    \node [gray] at (15,-1.3) {\bf \scriptsize 29703};
    \node [] at (15,-2) {
    \begin{tikzpicture}
     \draw [thick] (0,0) circle [radius=0.5];
     \draw [thick] (0.5,0)--(-0.25,0.433)--(-0.25,-0.433)--(0.5,0);
     \draw [thick] (-0.25,0.433) to [out=330,in=30] (-0.25,-0.433);
    \end{tikzpicture}};
    \node [gray] at (0.25,-3.3) {\bf \scriptsize 32640};
    \node [] at (0.25,-4) {
    \begin{tikzpicture}
     \draw [thick] (0,0) circle [radius=0.5] (0.75,0) circle [radius=0.25];
     \draw [thick] (-0.5,0) to [out=0,in=90] (0,-0.5);
     \draw [thick] (-0.5,0) to [out=0,in=270] (0,0.5);
     \draw [thick] (0,0.5) to [out=270,in=180] (0.5,0);
     \end{tikzpicture}};
    \node [gray] at (2.25,-3.3) {\bf \scriptsize 32576};
    \node [] at (2.25,-4) {
    \begin{tikzpicture}
     \draw [thick] (0,0) circle [radius=0.5] (0.75,0) circle [radius=0.25];
     \draw [thick] (-0.5,0) to [out=0,in=90] (0,-0.5);
     \draw [thick] (0,-0.5) to [out=90,in=180] (0.5,0);
     \draw [thick] (0,0.5)--(0,-0.5);
    \end{tikzpicture}};
    \node [gray] at (4.5,-3.3) {\bf \scriptsize 32528};
    \node [] at (4.5,-4) {
    \begin{tikzpicture}
     \draw [thick] (0,0) circle [radius=0.5] (1,0) circle [radius=0.5];
     \draw [thick] (0,0.5) to [out=270,in=180] (0.5,0);
     \draw [thick] (0,-0.5) to [out=90,in=180] (0.5,0);
     \draw [thick] (0.5,0)--(1.5,0);
     \end{tikzpicture}};
    \node [gray] at (7,-3.3) {\bf \scriptsize 32513};
    \node [] at (7,-4) {
    \begin{tikzpicture}
     \draw [thick] (0,0) circle [radius=0.5] (-0.75,0) circle [radius=0.25] (0.75,0) circle [radius=0.25];
     \draw [thick] (-0.5,0)--(0.5,0) (0,0)--(0,-0.5);
    \end{tikzpicture}};     
    \node [gray] at (9,-3.3) {\bf \scriptsize 32386};
    \node [] at (9,-4) {
    \begin{tikzpicture}
     \draw [thick] (0,0) circle [radius=0.5];
     \draw [thick] (0,-0.5) to [out=90,in=180] (0.5,0);
     \draw [thick] (-0.5,0) to [out=0,in=270] (0,0.5);
     \draw [thick] (0,0.5) to [out=270,in=180] (0.5,0);
     \draw [thick] (0,0.5)--(0.5,0);
     \end{tikzpicture}};
    \node [gray] at (10.5,-3.3) {\bf \scriptsize 32274};
    \node [] at (10.5,-4) {
    \begin{tikzpicture}
     \draw [thick] (0,0) circle [radius=0.5];
     \draw [thick] (0,0) ellipse [x radius=0.15,y radius=0.5];
     \draw [thick] (-0.5,0)--(0,-0.5)--(0.5,0);
    \end{tikzpicture}};
    \node [gray] at (12,-3.3) {\bf \scriptsize 32266};
    \node [] at (12,-4) {
    \begin{tikzpicture}
     \draw [thick] (0,0) circle [radius=0.5];
     \draw [thick] (-0.5,0) to [out=0,in=90] (0,-0.5);
     \draw [thick] (0,-0.5) to [out=90,in=180] (0.5,0);
     \draw [thick] (0,0.5)--(0,-0.5) (-0.5,0)--(0,-0.5);
    \end{tikzpicture}};
    \node [gray] at (13.75,-3.3) {\bf \scriptsize 32259};
    \node [] at (13.75,-4) {
    \begin{tikzpicture}
     \draw [thick] (0,0) circle [radius=0.5] (-0.75,0) circle [radius=0.25];
     \draw [thick] (0.25,0) ellipse [x radius=0.25,y radius=0.1];
     \draw [thick] (-0.5,0)--(0,0)--(0,-0.5);
    \end{tikzpicture}};
    \node [gray] at (0,-4.8) {\bf \scriptsize 31380};
    \node [] at (0,-5.5) {
    \begin{tikzpicture}
     \draw [thick] (0,0) circle [radius=0.5];
     \draw [thick] (-0.5,0) to [out=0,in=270] (0,0.5);
     \draw [thick] (-0.5,0) to [out=0,in=90] (0,-0.5);
     \draw [thick] (0,-0.5) to [out=90,in=180] (0.5,0);
     \draw [thick] (0,0.5)--(0,-0.5);
    \end{tikzpicture}};
    \node [gray] at (1.5,-4.8) {\bf \scriptsize 31246};
    \node [] at (1.5,-5.5) {
    \begin{tikzpicture}
     \draw [thick] (0,0) circle [radius=0.5];
     \draw [thick] (-0.5,0)--(0.5,0) (-0.5,0)--(0,-0.5);
     \draw [thick] (0,-0.25) ellipse [x radius=0.1, y radius=0.25];
    \end{tikzpicture}};
    \node [gray] at (3,-4.8) {\bf \scriptsize 30876};
    \node [] at (3,-5.5) {
    \begin{tikzpicture}
     \draw [thick] (0,0) circle [radius=0.5];
     \draw [thick] (-0.5,0) to [out=0,in=270] (0,0.5);
     \draw [thick] (-0.5,0) to [out=0,in=90] (0,-0.5);
     \draw [thick] (0,-0.5) to [out=90,in=180] (0.5,0);
     \draw [thick] (0,0.5) to [out=270,in=180] (0.5,0);
    \end{tikzpicture}};
    \node [gray] at (4.5,-4.8) {\bf \scriptsize 30862};
    \node [] at (4.5,-5.5) {
    \begin{tikzpicture}
     \draw [thick] (0,0) circle [radius=0.5];
     \draw [thick] (0.25,0) ellipse [x radius=0.25,y radius=0.1];
     \draw [thick] (-0.5,0)--(0,0)--(0,-0.5)--(-0.5,0);
    \end{tikzpicture}};
    \node [gray] at (6,-4.8) {\bf \scriptsize 30222};
    \node [] at (6,-5.5) {
    \begin{tikzpicture}
     \draw [thick] (0,0) circle [radius=0.5] (0.25,0) circle [radius=0.25];
     \draw [thick] (-0.5,0)--(0.5,0) (0,0)--(0,-0.5);
    \end{tikzpicture}};
    \node [gray] at (0,-6.8) {\bf \scriptsize 32704};
    \node [] at (0,-7.5) {
    \begin{tikzpicture}
     \draw [thick] (0,0) circle [radius=0.5];
     \draw [thick] (-0.5,0) to [out=0,in=270] (0,0.5);
     \draw [thick] (-0.5,0) to [out=0,in=90] (0,-0.5);  
     \draw [thick] (0,-0.5)--(0.5,0) (0,-0.5)--(0.354,0.354);
    \end{tikzpicture}};
    \node [gray] at (1.75,-6.8) {\bf \scriptsize 32648};
    \node [] at (1.75,-7.5) {
    \begin{tikzpicture}
     \draw [thick] (0,0) circle [radius=0.5] (0.75,0) circle [radius=0.25];
     \draw [thick] (-0.5,0) to [out=0,in=90] (0,-0.5);  
     \draw [thick] (0,-0.5)--(0,0.5) (0,0)--(0.5,0);
    \end{tikzpicture}};
    \node [gray] at (3.75,-6.8) {\bf \scriptsize 32608};
    \node [] at (3.75,-7.5) {
    \begin{tikzpicture}
     \draw [thick] (0,0) circle [radius=0.5] (0.75,0) circle [radius=0.25];
     \draw [thick] (0,-0.5)--(0,0.5) (0.5,0)--(-0.5,0);
    \end{tikzpicture}};
    \node [gray] at (6,-6.8) {\bf \scriptsize 32592};
    \node [] at (6,-7.5) {
    \begin{tikzpicture}
     \draw [thick] (0,0) circle [radius=0.5] (1,0) circle [radius=0.5];
     \draw [thick] (-0.5,0)--(1.5,0) (0,0.5)--(1,0.5);
    \end{tikzpicture}};
    \node [gray] at (8.5,-6.8) {\bf \scriptsize 32529};
    \node [] at (8.5,-7.5) {
    \begin{tikzpicture}
     \draw [thick] (0,0) circle [radius=0.5] (1,0) circle [radius=0.5];
     \draw [thick] (0,0)--(1.5,0) (0,0.5)--(0,-0.5);
    \end{tikzpicture}};
    \node [gray] at (10.5,-6.8) {\bf \scriptsize 32518};
    \node [] at (10.5,-7.5) {
    \begin{tikzpicture}
     \draw [thick] (0,-0.5) arc (-90:180:0.5);
     \draw [thick] (-0.25,0) ellipse [x radius=0.25,y radius=0.07] (0,-0.25) ellipse [x radius=0.07, y radius=0.25]; 
     \draw [thick] (0.1,0) circle [radius=0.1];
     \draw [thick] (0.2,0)--(0.5,0); 
    \end{tikzpicture}};
    \node [gray] at (12.25,-6.8) {\bf \scriptsize 32394};
    \node [] at (12.25,-7.5) {
    \begin{tikzpicture}
     \draw [thick] (0,-0.5)--(0.5,-0.5) to [out=0,in=270] (1,0) to [out=90,in=0] (0.5,0.5)--(0,0.5) to [out=180,in=90] (-0.5,0) to [out=270,in=180] (0,-0.5);
     \draw [thick] (0,-0.5)--(0,0.5) (0.5,-0.5)--(0.5,0.5) (0,0.5)--(0.5,0);
     \draw [thick] (0,-0.5) to [out=135,in=270] (-0.25,0) to [out=90,in=215] (0,0.5);
    \end{tikzpicture}};
    \node [gray] at (14,-6.8) {\bf \scriptsize 32390};
    \node [] at (14,-7.5) {
    \begin{tikzpicture}
     \draw [thick] (0,0) circle [radius=0.5];
     \draw [thick] (-0.5,0)--(0,0.5) (0.5,0)--(0,0)--(0,-0.5);
     \draw [thick] (0,0.25) ellipse [x radius=0.1, y radius=0.25];
    \end{tikzpicture}};
    \node [gray] at (0,-8.3) {\bf \scriptsize 32329};
    \node [] at (0,-9) {
    \begin{tikzpicture}
     \draw [thick] (0,0) circle [radius=0.5];
     \draw [thick] (0.476,0.155)--(0,0.5)--(-0.476,0.155)--(-0.294,-0.405)--(0.294,-0.405);
    \end{tikzpicture}};
    \node [gray] at (1.75,-8.3) {\bf \scriptsize 32278};
    \node [] at (1.75,-9) {
    \begin{tikzpicture}
     \draw [thick] (0,-0.5)--(0.5,-0.5) to [out=0,in=270] (1,0) to [out=90,in=0] (0.5,0.5)--(0,0.5) to [out=180,in=90] (-0.5,0) to [out=270,in=180] (0,-0.5);
     \draw [thick] (0,-0.5)--(0,0.5) (0.5,-0.5)--(0.5,0.5) (0,-0.5)--(0.5,0) (0,-0.5)--(0.5,0.5);
    \end{tikzpicture}};
    \node [gray] at (3.5,-8.3) {\bf \scriptsize 32270};
    \node [] at (3.5,-9) {
    \begin{tikzpicture}
     \draw [thick] (0,0) circle [radius=0.5];
     \draw [thick] (-0.5,0)--(0.5,0) (0,0)--(0,0.5);
     \draw [thick] (0,-0.25) ellipse [x radius=0.1,y radius=0.25];
    \end{tikzpicture}};
    \node [gray] at (5,-8.3) {\bf \scriptsize 32267};
    \node [] at (5,-9) {
    \begin{tikzpicture}
     \draw [thick] (0,0) circle [radius=0.5];
     \draw [thick] (-0.5,0) to [out=0,in=270] (0,0.5);
     \draw [thick] (0,-0.5)--(0,0.5);
     \draw [thick] (0.25,0) ellipse [x radius=0.25,y radius=0.1];
    \end{tikzpicture}};
    \node [gray] at (6.75,-8.3) {\bf \scriptsize 31516};
    \node [] at (6.75,-9) {
    \begin{tikzpicture}
     \draw [thick] (0,-0.5)--(0.5,-0.5) to [out=0,in=270] (1,0) to [out=90,in=0] (0.5,0.5)--(0,0.5) to [out=180,in=90] (-0.5,0) to [out=270,in=180] (0,-0.5);
     \draw [thick] (0.5,-0.5)--(0.5,0.5) (0,0.5)--(0.5,-0.5) (0,-0.5)--(0.5,0.5);
    \end{tikzpicture}};
    \node [gray] at (8.75,-8.3) {\bf \scriptsize 31388};
    \node [] at (8.75,-9) {
    \begin{tikzpicture}
     \draw [thick] (0,-0.5)--(0.5,-0.5) to [out=0,in=270] (1,0) to [out=90,in=0] (0.5,0.5)--(0,0.5) to [out=180,in=90] (-0.5,0) to [out=270,in=180] (0,-0.5);
     \draw [thick] (0,-0.5)--(0,0.5) (0.5,-0.5)--(0.5,0.5) (0,0.5)--(0.5,0);
     \draw [thick] (0.5,-0.5) arc (0:180:0.25);
    \end{tikzpicture}};
    \node [gray] at (10.75,-8.3) {\bf \scriptsize 30231};
    \node [] at (10.75,-9) {
    \begin{tikzpicture}
     \draw [thick] (0,-0.5)--(0.5,-0.5) to [out=0,in=270] (1,0) to [out=90,in=0] (0.5,0.5)--(0,0.5) to [out=180,in=90] (-0.5,0) to [out=270,in=180] (0,-0.5);
     \draw [thick] (0.25,-0.5)--(0.5,0.5) (0.25,-0.5)--(0,0.5) (0,0.5)--(0.38,0) (0.38,0)--(0.12,0);
    \end{tikzpicture}};
\end{tikzpicture}
\caption{Five-loop vacuum topologies contributing to NLSM renormalization, grouped by the number of propagators from five to nine. Topologies with more than nine propagators do not contribute in the present computation.}\label{fig:5-loop-vacuum}
\end{figure}
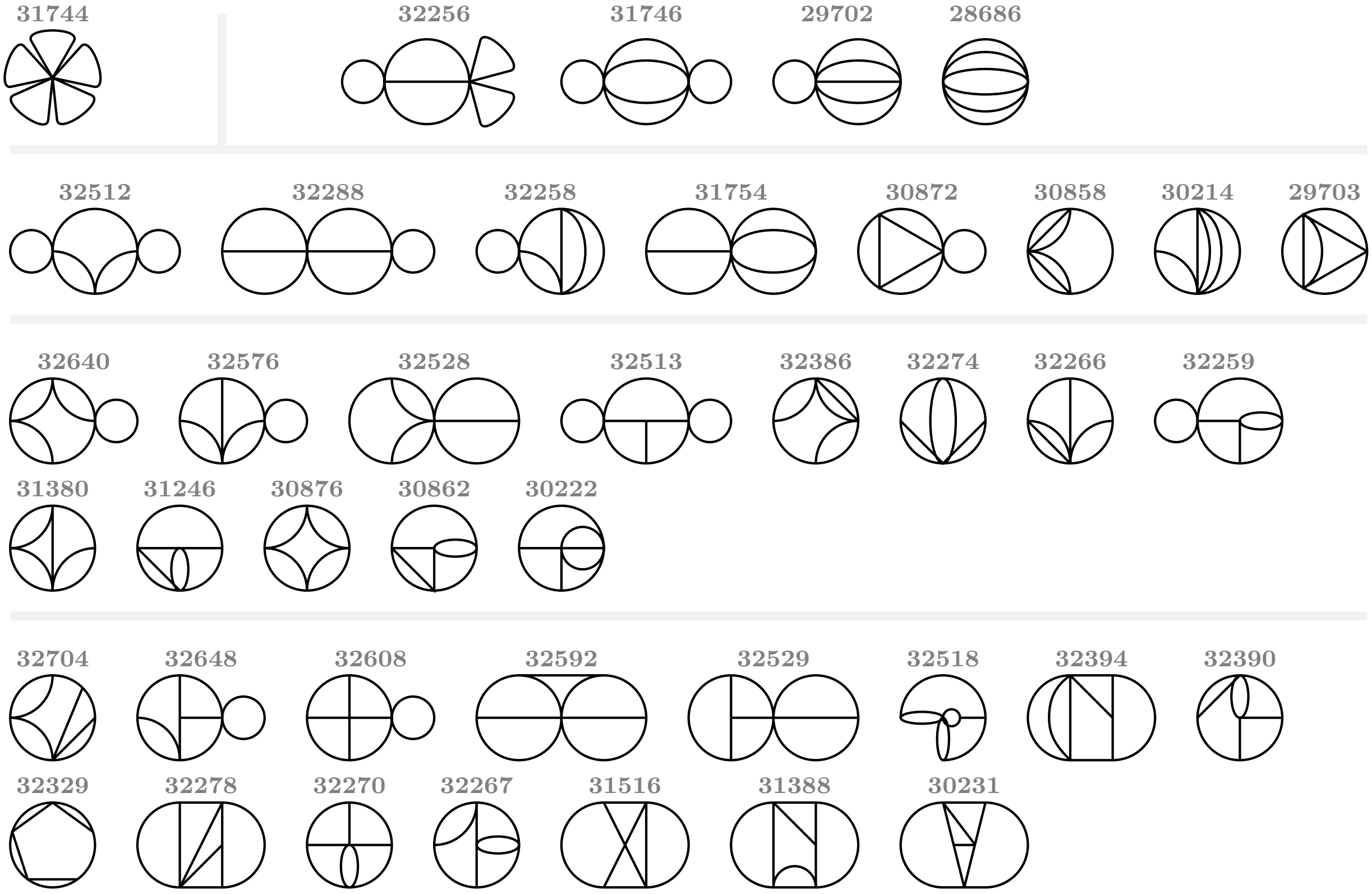

Expanding the constraint and source terms in Lagrangian generate infinite number of $(2v+2)$-vertex, with $v=1,2,...$. But at a fixed loop order only finitely many vertices contribute. We have generated the two-point diagrams and the vacuum diagrams with one $\phi^Q$ insertion through five loops using custom code. The number of Feynman graphs contributing to them is listed below (L$^k$ denotes $k$-loop order),
\begin{center}
\begin{tabular}{|c||c|c|c|c|c||c|c|c|c|c|}
  \hline
   & 2-pt L$^1$ & 2-pt L$^2$ & 2-pt L$^3$ & 2pt L$^4$ & 2-pt L$^5$ & $\phi^{Q}$-L$^1$ &  $\phi^{Q}$-L$^2$ &  $\phi^{Q}$-L$^3$ &  $\phi^{Q}$-L$^4$  &  $\phi^{Q}$-L$^5$  \\  \hline
  \#.graph & 1 & 3 & 10 & 44 & 215 & 1 & 2 & 7 & 25 & 114 \\
  \hline
\end{tabular}
\end{center}
Feynman integrands are generated from these Feynman diagrams by assigning Feynman rules in \cite{Zinn:2021QFT} to them. After setting external momenta to zero, these integrals become massive vacuum integrals. Distinct diagrams can lead to the same vacuum integral after the external momenta are set to zero and loop momenta are relabeled. We classify the resulting integrals by the vacuum topologies of \cite{Luthe:2015ngq}. Counting loops, vertices, and edges shows that the $L$-loop NLSM calculation requires at most $2L-1$ distinct propagators. The contributing topologies are displayed in Fig.(\ref{fig:upto-4loop}) and Fig.(\ref{fig:5-loop-vacuum}), with digital labels following convention in \cite{Luthe:2015ngq}. 

Next is to compute these massive vacuum integrals in $\overline{\mbox{MS}}$ scheme to appropriate $\epsilon$ orders. The required Laurent expansions are about $D=2$, whereas much of the existing high precision vacuum integral literature concerns expansions about three or four dimensions \cite{Laporta:2002pg,Schroder:2003kb,Moller:2012dop,Luthe:2015ngq}. Our strategy is to reduce them to master integrals by {\texttt{FIRE6}} package \cite{Smirnov:2019qkx}, and evaluate the master integrals numerically in $D=2-2\epsilon$ with \texttt{AMFlow} \cite{Liu:2017jxz,Liu:2021wks,Liu:2022tji,Liu:2022mfb,Liu:2022chg,Huang:2026rjb}. The expansions are retained to the orders in $\epsilon$ needed for the five-loop counterterms. As an example, we use the following five-loop family, with the common mass squared set to one,
\begin{eqnarray}
 &&\Bigl\{\ell_5^2+1,~\ell_2^2+1,~\ell_3^2+1,~\ell_4^2+1,~\ell_1^2+1,~(\ell_1+\ell_2)^2+1,~
(\ell_1+\ell_2+\ell_3)^2+1,~(\ell_2+\ell_3+\ell_4)^2+1~, \nonumber \\
&&~~~(\ell_1+\ell_2+\ell_3+\ell_4+\ell_5)^2+1,~(\ell_2+\ell_4)^2+1,~(\ell_1+\ell_5)^2,~(\ell_2+\ell_5)^2,~(\ell_3+\ell_4)^2,~
(\ell_3+\ell_5)^2,~(\ell_4+\ell_5)^2\Bigr\}~,\nonumber
\end{eqnarray}
where $\{\ell_1,\ell_2,\ell_3,\ell_4,\ell_5\}$ are loop momenta. The topology labeled {\bf \color{gray} 31516} in Fig.(\ref{fig:5-loop-vacuum}) reduces to four master integrals. Their numerical expansions generated by {\verb!AMFlow!} are
{\scriptsize
\begin{align}
& {{I}[1, 1, 1, 1, 1, 1, 1, 1, 1, 0, 0, 0, 0, 0, 0]=0.53780370379329402275950928399675560468846281430838}\nonumber\\
&~~~-1.2974776493472500786969940312660427203566744759881\epsilon+3.9165189994327860012831591843713690016917048982236\epsilon^2\nonumber\\
&~~~-8.1415495881677249713824348848517589453536047532805\epsilon^3+16.550181006870557583950776350517585924382163731010\epsilon^4~,\nonumber\\
&{I}[1, 1, 1, 1, 1, 1, 1, 1, 2, 0, 0, 0, 0, 0, 0]= 0.20168377224481666216139297334117385013645767834151\nonumber\\
&~~~-0.16737528211524942821852772464587515912147279453612 \epsilon+0.72852159798416639165341220825844602540721303916579\epsilon^2\nonumber\\
&~~~-0.82455117616717071579826862554463480893171185085652\epsilon^3+1.6694579507300061475143095173193167972812686757578\epsilon^4~,\nonumber\\
&{I}[1, 1, 1, 1, 1, 1, 1, 2, 1,0,  0, 0, 0, 0, 0]=0.22991444576869283060989796562180682203371386424302\nonumber\\
&~~~-0.24944204776531697245125230448855116779473702591641\epsilon+0.94139166086069152217026314362889928767619478842242 \epsilon^2\nonumber\\
&~~~-1.2678952348509348301724045443040147176865612952928\epsilon^3+2.4869603143136935799990766966240396704373025973133\epsilon^4~,\nonumber\\
&{I}[1, 1, 1, 1, 1, 1, 2, 1, 1,0, 0, 0, 0, 0, 0]=0.25906987114952697148348023446196590718268692037285\nonumber\\
&~~~-0.33463319302563240942748079395861095753083426348392\epsilon+1.1686793270667329684512303251650601047427605341251\epsilon^2\nonumber\\
&~~~-1.7550225877011380277913100767168938869810009496011\epsilon^3+3.4169729617902260168224493231736077644923038092720\epsilon^4~.\nonumber
\end{align}
}
\!\!This is the most complicated sector required in the present calculation. Results for the full set of vacuum integrals through five loops are provided in the supplemental material.

\section{Five-loop renormalization group functions}
\label{sec:result}

Substituting the vacuum integral expansions into correlation functions produces poles in $\epsilon$ accompanied by powers of $\ln(h/\mu^2)$. Requiring cancellation of the UV poles systematically determines the renormalization factors solely from their associated correlation functions. Lower loop counterterms entering the same conditions provide additional consistency checks\footnote{In the OPE approach to renormalization \cite{Huang:2024hsn}, logarithms of $p^2/\mu^2$ play an analogous role.}. Subsequently, analytical expressions for $Z$-factors are derived via the PSLQ algorithm \cite{Ferguson1992,Ferguson1999,Acres2021}, which identifies integer relations from high precision numerical data.

Writing $\beta(g):=\partial g/\partial \ln \mu$, the two-point function $\langle \pi_i\pi_j\rangle$  yields 
\begin{eqnarray}
\frac{\partial g}{\partial\ln \mu}&=&-2\epsilon g-2g^{2}(N-2)-4g^{3}(N-2)-2g^{4}(N-2)(N+2)\nonumber\\
&&~~~~~~+\frac{g^{5}}{3}(N-2)\big(4N^{2}-8N(9\zeta_3+11)+8(27\zeta_3+17)\big)\nonumber\\
&&~~~~~~+\frac{g^{6}(N-2)}{30}\Big(30N^{3}(2\zeta_3-1)+N^{2}(9\pi^{4}+1440\zeta_3-110)\nonumber\\
&&~~~~~~~~~~~~~~~~~~~~~~~~~~-5N(9\pi^{4}+4644\zeta_3+464)
+2(27\pi^{4}+27300\zeta_3+2660)\Big)~,\label{eqn:beta-function}
\end{eqnarray}
where the Riemann zeta function $\zeta_3=\zeta(3)$. With the convention $\gamma=\frac{1}{2}\frac{\partial\ln Z}{\partial\ln \mu}$, the field anomalous dimension is
\begin{eqnarray}
\gamma&=&g(N-1)+3g^3(N-1)(N-2)-\frac{g^4}{3}(N-1)(N-2)\Big(N(6\zeta_3+8)-(18\zeta_3+40) \Big)\label{eqn:field-anomalous}\\
&&+\frac{g^5}{60}(N-1)(N-2)\Big(N^2(2 \pi ^4+ 180 \zeta_3+150)-N(7 \pi ^4+1800 \zeta_3-210)+(3\pi^4+3780\zeta_3-540)\Big)~.\nonumber
\end{eqnarray}
For the composite operators, the identity $Z_{\phi^1}=Z^{-\frac{1}{2}}$ describes the field normalization. The UV finiteness of eqn.(\ref{eqn:phiQ-anomalous}) alone completely fixes $Z_{\phi^Q}$, and from which we derive
\begin{eqnarray}
\gamma_{\phi^Q}=Q(N+Q-2)\Big( && g+3g^3(N-2)-{2g^4}(N-2)\Big( Q(N+Q-2)\zeta_3+\frac{4 N-6 \zeta_3-20}{3} \Big)\nonumber\\
&&~~+\frac{g^5}{60}(N-2)\Big(2Q(N+Q-2)(N\pi^4-360 \zeta_3-2 \pi ^4)\nonumber\\
&&~~~~~+30 N^2 (6 \zeta_3+5)-N(1080 \zeta_3+\pi ^4-210)+3060 \zeta_3-\pi^4-540 \Big) ~\Big)~.\label{eqn:gamma-Q}
\end{eqnarray}

The new five-loop contributions are the $g^6$ term in the beta function and the $g^5$ terms in the anomalous dimensions. Our results are consistent with all known results in the literature. The lower order terms reproduce results in \cite{Bernreuther:1986js,Wegner:1987gu}, after identifying $\epsilon\to -2\epsilon$, $t^k\to 2^{k-1}g^k$ in their results due to different convention. The field and operator $\phi^Q$ anomalous dimensions through four loops are also identical between our results and those in \cite{Bernreuther:1986js,Wegner:1987gu}, after associating an additional overall factor $(-2)$ due to convention. Within our expressions, setting $Q=1$ in eqn.(\ref{eqn:gamma-Q}) reproduces eqn.(\ref{eqn:field-anomalous}), and every quantum term in the beta function contains the expected factor $(N-2)$. 

Solving $\beta(g)=0$ order by order produces the non-trivial fixed point
\begin{align}
g^\ast&=-\frac{\epsilon}{N-2}-\frac{2\epsilon^2}{(N-2)^2}+\frac{(N-6)}{(N-2)^3}\epsilon^3+\frac{2(N^2-N (18 \zeta_3+7)+54 \zeta_3+4)}{3(N-2)^4}\epsilon^4\\
&-\frac{N^3 (60 \zeta_3-30)+N^2(1440 \zeta_3+9 \pi^4-410)-N(14580 \zeta_3+45 \pi^4-3920)+28680 \zeta_3+54 \pi^4-6920}{60(N-2)^5}\epsilon^5~.\nonumber
\end{align}
This result is computed in $D=2-2\epsilon$ dimension. For $d=2+\varepsilon$, one has $\epsilon=-\varepsilon/2$, so the leading term of $g^\ast$ is positive for $N>2$ and describes the weakly coupled UV fixed point. Evaluating the operator dimensions at $g^\ast$ and expanding in $1/N$, we recover the available leading and sub-leading large-$N$ results \cite{Vasiliev:1981dg,Vasiliev:1982dc,Lang:1990re,Vasiliev:1993ux,Derkachov:1997ch}. This checks the analytic perturbative coefficients independently of the diagrammatic construction, since no large-$N$ constraints were imposed in their determination. These results are provided in the supplemental material.

\section{Scaling dimensions at fixed points}
\label{sec:critical}

This section has two purposes: to estimate operator dimensions at the NLSM critical point in three dimensions and to identify which aspects of the $O(N)$ universality conjecture can be tested by a finite order comparison. We compare the NLSM point with the Wilson-Fisher point of the quartic scalar theory. To distinguish the physical expansion from the dimensional regulator, write $d=2+\varepsilon$ with $\varepsilon=-2\epsilon$. Thus $d=3$ corresponds to $\epsilon=-1/2$ in the renormalization formulas above and to $\varepsilon=1$ in the expansion about two dimensions. The quartic theory is continued from $d=4-\epsilon$ to $d=3$ using the five-loop operator results in \cite{Jin:2022nqq}. The NLSM fixed point is ultraviolet in its coupling description, whereas the Wilson-Fisher point is infrared in the quartic scalar theory. The proposed correspondence concerns their universal CFT data. We refer to the two fixed points separately, so that their comparison does not assume the universality relation under investigation. 

We focus on the fundamental field $n^a$ and the traceless symmetric tensors $\phi^2$ and $\phi^4$. The field scaling dimension determines the power-law decay of its two-point function, $\langle n^a(x)n^b(0)\rangle\propto\delta^{ab}|x|^{-2\Delta_n}$, and hence the exponent $\eta=2\Delta_n-(d-2)$. For a source coupled to a rank-$Q$ tensor, the renormalization group eigenvalue is $y_Q=d-\Delta_{\phi^Q}$, whose sign determines whether that perturbation grows or decreases under coarse graining. The $Q=2$ and $Q=4$ results therefore test the response to quadratic and quartic anisotropies respectively \cite{Pelissetto:2000ek,Chester:2020iyt}. These are distinct from the singlet thermal operator and its correlation-length exponent. The perturbative fixed point near two dimensions is directly applicable for $N>2$. Values obtained by formally continuing the formulas to $N\leq2$ must be interpreted separately. In particular, the $N=2$ entries for which the numerical procedure has no fixed point candidate are stored as zero in the data set. These entries are not predictions of vanishing operator dimensions. The two-dimensional $O(2)$ model requires vortex physics beyond the smooth field perturbative expansion \cite{Kosterlitz:1973}, while the $N=1$ unit-vector constraint has no continuous fluctuations of the type used here.

Finite perturbative series do not by themselves control the continuation to $d=3$. All values in this section are therefore resummation estimates rather than direct evaluations at a convergent coupling. We use Variational Perturbative Theory (VPT) \cite{Kleinert:2001ax,Hamprecht:2003vh} to resum the bare coupling series constructed from the renormalization factors at this dimension\footnote{The plotted NLSM and quartic scalar theory estimates use VPT. The large-$N$ reference points shown in the figures use Pad\'{e} approximants to the independent large-$N$ expansions.}. In the VPT, for general perturbative series with bare coupling factor $g_0$ in the form,
\begin{equation}
f(g_0)=\sum_{n=0}f_n g_0^n~,
\end{equation}
the resummation takes the following steps. For $f(g_0)$ truncated at $g_0^{k-1}$-order, firstly, replace $g_0$ by $s(1-g'r)^{-q}$,  where $s$ and $q$ are variational parameters and $g'$ is a bookkeeping variable. Secondly, for the term proportional to $f_ns^n$, expand in $g'$ through order $k-1-n$. Then set $r=\sigma/g'$ with $\sigma=1$, and the non-constant part becomes
\begin{equation}
P(s,q)=\sum_{n=1}^{k-1}f_ns^n\sum_{m=0}^{k-1-n}\binom{nq+m-1}{m}~,\label{eqn:VPT}
\end{equation}
where $\binom{n}{k}$ is the binomial coefficient. The exponent $q$ is a resummation parameter, which is unrelated to the operator rank $Q$. Candidate values are obtained by evaluating $P$ at real stationary or inflection points,
\begin{equation}
  \partial_sP(s,q)=0~~~\mbox{or}~~~\partial_s^2P(s,q)=0~,
\end{equation}
with the choice between these families specified by the numerical prescription. On the beta function side, $q$ is fixed by requiring the resummed polynomial and its first derivative with respect to $s$ to vanish simultaneously, selecting a positive real double root on the regular branch. The branch used for the large-$N$ continuation approaches $q=1$. When several real branches exist, the numerical procedure anchors the choice at large $N$ and follows it toward smaller $N$ using second-order extrapolation. With this algorithm, we generated the resummed numeric values for scaling dimensions up to $N=5000$, and use their loop-order dependence to assess the stability of the estimates.

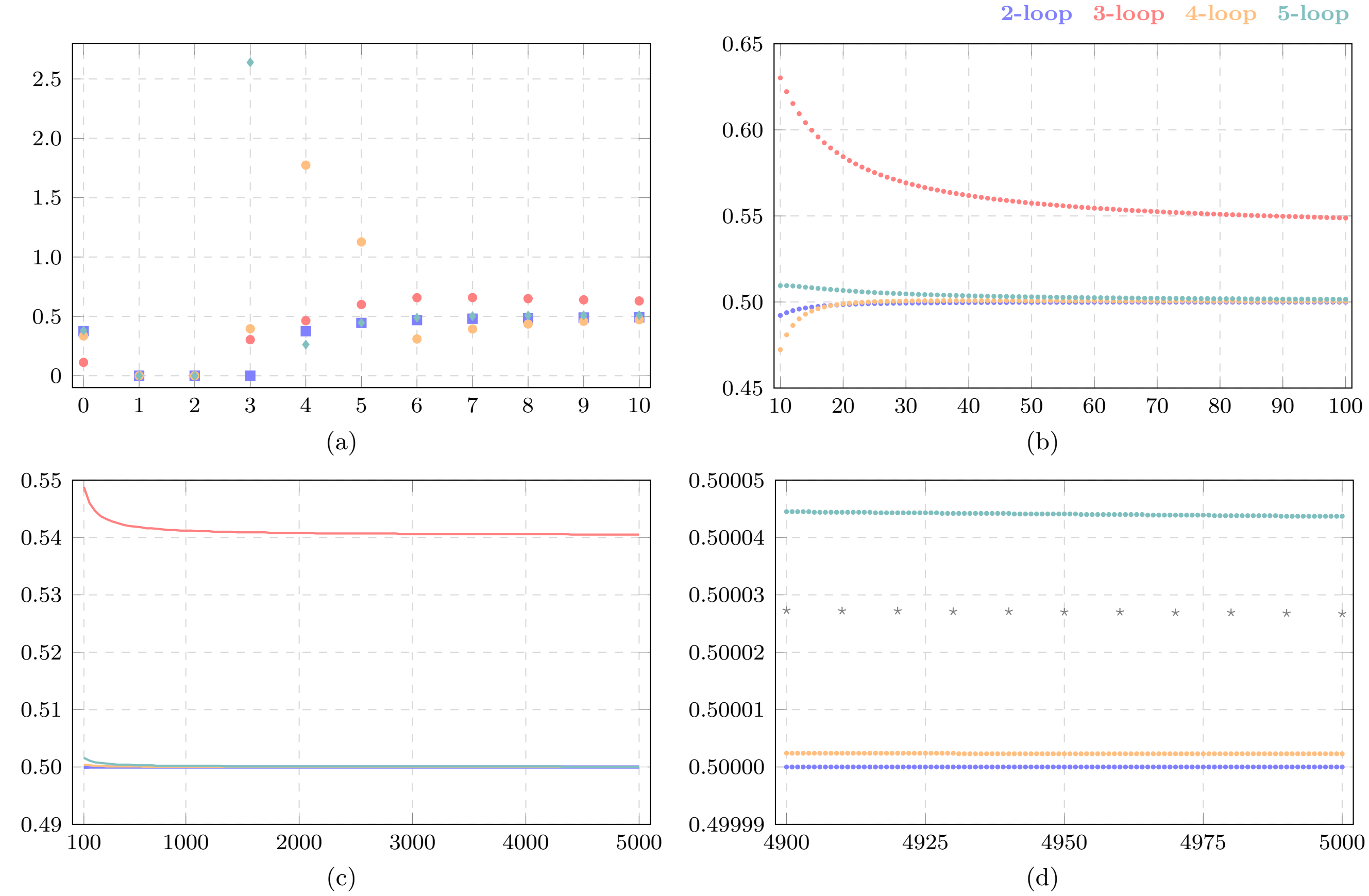
\begin{figure}
\centering
\begin{tikzpicture}
%
\node at (10.7,2.8) {{\bf \scriptsize \color{blue!50} 2-loop}~~{\bf \scriptsize \color{red!50} 3-loop}~~{\bf \scriptsize \color{orange!50} 4-loop}~~{\bf \scriptsize \color{teal!50} 5-loop}};
\node at (0,-2.7) {{\footnotesize (a)}};
\node at (9,-2.7) {{\footnotesize (b)}};
\node at (0,-8.3) {{\footnotesize (c)}};
\node at (9,-8.3) {{\footnotesize (d)}};
\node at (0,0) {
\begin{tikzpicture}
\begin{axis}[
    width=9cm,
    height=6cm,
    xmin=-0.2, xmax=10.2,
    ymin=-0.1, ymax=2.8,
    xtick={0,1,2,3,4,5,6,7,8,9,10},
    ytick={0,0.5,1,1.5,2,2.5},
    yticklabels={0,0.5,1.0,1.5,2.0,2.5},
    grid=major,
    grid style={dashed,gray!30},
    legend pos=north west, 
    legend cell align={left},
    legend style={draw=none, fill=none},
    tick label style={font=\scriptsize},
    label style={font=\scriptsize},
]
\addplot[
    only marks, 
    mark=square*,
    mark size=1.7pt,
    mark options={fill=blue!50,draw=blue!50},
] table {
x y
0 0.375
1 0.0
2 0.0
3 0.0
4 0.375
5 0.4444
6 0.4688
7 0.48
8 0.4861
9 0.4898
10 0.4922
};
\addplot[
    only marks,
    mark=*,
    mark size=1.5pt,
    mark options={fill=red!50,draw=red!50},
] table {
x   y
0 0.1125
1 0.0
2 0.0
3 0.3037
4 0.4635
5 0.5999
6 0.6574
7 0.6586
8 0.6496
9 0.6395
10 0.6302
};
\addplot[
    only marks,
    mark=*,
    mark size=1.5pt,
    mark options={fill=orange!50,draw=orange!50},
] table {
x   y
0 0.3352
1 0.0
2 0.0
3 0.3958
4 1.774
5 1.127
6 0.3098
7 0.3937
8 0.4356
9 0.4587
10 0.4723
};
\addplot[
    only marks,
    mark=diamond*,
    mark size=1.5pt,
    mark options={fill=teal!50,draw=teal!50},
] table {
x   y
0 0.3814
1 0.0
2 0.0
3 2.64
4 0.2623
5 0.4459
6 0.4889
7 0.5023
8 0.5071
9 0.5089
10 0.5095
};
\end{axis}
\end{tikzpicture}
};
\node at (9,0.1) {
\begin{tikzpicture}
\begin{axis}[
    width=9cm,
    height=6cm,
    xmin=9, xmax=101,
    ymin=0.45, ymax=0.65,
    xtick={10,20,30,40,50,60,70,80,90,100},
    ytick={0.45,0.5,0.55,0.6,0.65},
    yticklabels={0.45,0.50,0.55,0.60,0.65},
    grid=major,
    grid style={dashed,gray!30},
    legend pos=north west, 
    legend cell align={left},
    legend style={draw=none, fill=none},
    tick label style={font=\scriptsize},
    label style={font=\scriptsize},
]
\addplot[
    only marks, 
    mark=*,
    mark size=0.7pt,
    mark options={fill=blue!50,draw=blue!50},
] table {
x y
10 0.4922
11 0.4938
12 0.495
13 0.4959
14 0.4965
15 0.497
16 0.4974
17 0.4978
18 0.498
19 0.4983
20 0.4985
21 0.4986
22 0.4988
23 0.4989
24 0.499
25 0.4991
26 0.4991
27 0.4992
28 0.4993
29 0.4993
30 0.4994
31 0.4994
32 0.4994
33 0.4995
34 0.4995
35 0.4995
36 0.4996
37 0.4996
38 0.4996
39 0.4996
40 0.4997
41 0.4997
42 0.4997
43 0.4997
44 0.4997
45 0.4997
46 0.4997
47 0.4998
48 0.4998
49 0.4998
50 0.4998
51 0.4998
52 0.4998
53 0.4998
54 0.4998
55 0.4998
56 0.4998
57 0.4998
58 0.4998
59 0.4998
60 0.4999
61 0.4999
62 0.4999
63 0.4999
64 0.4999
65 0.4999
66 0.4999
67 0.4999
68 0.4999
69 0.4999
70 0.4999
71 0.4999
72 0.4999
73 0.4999
74 0.4999
75 0.4999
76 0.4999
77 0.4999
78 0.4999
79 0.4999
80 0.4999
81 0.4999
82 0.4999
83 0.4999
84 0.4999
85 0.4999
86 0.4999
87 0.4999
88 0.4999
89 0.4999
90 0.4999
91 0.4999
92 0.4999
93 0.4999
94 0.4999
95 0.4999
96 0.4999
97 0.4999
98 0.4999
99 0.4999
100 0.4999
};
\addplot[
    only marks,
    mark=*,
    mark size=0.7pt,
    mark options={fill=red!50,draw=red!50},
] table {
x y
10 0.6302
11 0.6222
12 0.6153
13 0.6094
14 0.6042
15 0.5998
16 0.5959
17 0.5925
18 0.5895
19 0.5868
20 0.5844
21 0.5822
22 0.5802
23 0.5784
24 0.5767
25 0.5752
26 0.5738
27 0.5725
28 0.5714
29 0.5703
30 0.5692
31 0.5683
32 0.5674
33 0.5665
34 0.5657
35 0.565
36 0.5643
37 0.5636
38 0.563
39 0.5624
40 0.5618
41 0.5613
42 0.5608
43 0.5603
44 0.5598
45 0.5594
46 0.559
47 0.5586
48 0.5582
49 0.5578
50 0.5574
51 0.5571
52 0.5568
53 0.5565
54 0.5562
55 0.5559
56 0.5556
57 0.5553
58 0.555
59 0.5548
60 0.5545
61 0.5543
62 0.5541
63 0.5539
64 0.5536
65 0.5534
66 0.5532
67 0.553
68 0.5529
69 0.5527
70 0.5525
71 0.5523
72 0.5521
73 0.552
74 0.5518
75 0.5517
76 0.5515
77 0.5514
78 0.5512
79 0.5511
80 0.551
81 0.5508
82 0.5507
83 0.5506
84 0.5504
85 0.5503
86 0.5502
87 0.5501
88 0.55
89 0.5499
90 0.5498
91 0.5497
92 0.5496
93 0.5495
94 0.5494
95 0.5493
96 0.5492
97 0.5491
98 0.549
99 0.5489
100 0.5488
};
\addplot[
    only marks,
    mark=*,
    mark size=0.7pt,
    mark options={fill=orange!50,draw=orange!50},
] table {
x y
10 0.4723
11 0.4809
12 0.4864
13 0.4902
14 0.4929
15 0.4947
16 0.4961
17 0.4971
18 0.4979
19 0.4985
20 0.499
21 0.4993
22 0.4996
23 0.4998
24 0.5
25 0.5002
26 0.5003
27 0.5004
28 0.5005
29 0.5005
30 0.5006
31 0.5006
32 0.5007
33 0.5007
34 0.5007
35 0.5007
36 0.5008
37 0.5008
38 0.5008
39 0.5008
40 0.5008
41 0.5008
42 0.5008
43 0.5008
44 0.5008
45 0.5008
46 0.5008
47 0.5008
48 0.5008
49 0.5008
50 0.5007
51 0.5007
52 0.5007
53 0.5007
54 0.5007
55 0.5007
56 0.5007
57 0.5007
58 0.5007
59 0.5007
60 0.5007
61 0.5007
62 0.5007
63 0.5007
64 0.5006
65 0.5006
66 0.5006
67 0.5006
68 0.5006
69 0.5006
70 0.5006
71 0.5006
72 0.5006
73 0.5006
74 0.5006
75 0.5006
76 0.5006
77 0.5006
78 0.5006
79 0.5005
80 0.5005
81 0.5005
82 0.5005
83 0.5005
84 0.5005
85 0.5005
86 0.5005
87 0.5005
88 0.5005
89 0.5005
90 0.5005
91 0.5005
92 0.5005
93 0.5005
94 0.5005
95 0.5005
96 0.5005
97 0.5005
98 0.5005
99 0.5004
100 0.5004
};
\addplot[
    only marks,
    mark=*,
    mark size=0.7pt,
    mark options={fill=teal!50,draw=teal!50},
] table {
x y
10 0.5095
11 0.5095
12 0.5093
13 0.509
14 0.5086
15 0.5083
16 0.5079
17 0.5076
18 0.5073
19 0.507
20 0.5067
21 0.5064
22 0.5062
23 0.5059
24 0.5057
25 0.5055
26 0.5053
27 0.5052
28 0.505
29 0.5049
30 0.5047
31 0.5046
32 0.5044
33 0.5043
34 0.5042
35 0.5041
36 0.504
37 0.5039
38 0.5038
39 0.5037
40 0.5036
41 0.5035
42 0.5035
43 0.5034
44 0.5033
45 0.5033
46 0.5032
47 0.5031
48 0.5031
49 0.503
50 0.503
51 0.5029
52 0.5029
53 0.5028
54 0.5028
55 0.5027
56 0.5027
57 0.5026
58 0.5026
59 0.5025
60 0.5025
61 0.5025
62 0.5024
63 0.5024
64 0.5024
65 0.5023
66 0.5023
67 0.5023
68 0.5022
69 0.5022
70 0.5022
71 0.5021
72 0.5021
73 0.5021
74 0.5021
75 0.502
76 0.502
77 0.502
78 0.502
79 0.5019
80 0.5019
81 0.5019
82 0.5019
83 0.5019
84 0.5018
85 0.5018
86 0.5018
87 0.5018
88 0.5018
89 0.5017
90 0.5017
91 0.5017
92 0.5017
93 0.5017
94 0.5017
95 0.5016
96 0.5016
97 0.5016
98 0.5016
99 0.5016
100 0.5016
};
\end{axis}
\end{tikzpicture}
};
\node at (0,-5.5) {
\begin{tikzpicture}
\begin{axis}[
    width=9cm,
    height=6cm,
    xmin=0, xmax=5100,
    ymin=0.49, ymax=0.55,
    xtick={100,1000,2000,3000,4000,5000},
    xticklabels={100,1000,2000,3000,4000,5000},
    ytick={0.49,0.5,0.51,0.52,0.53,0.54,0.55},
    yticklabels={0.49,0.50,0.51,0.52,0.53,0.54,0.55},
    grid=major,
    grid style={dashed,gray!30},
    legend pos=north west, 
    legend cell align={left},
    legend style={draw=none, fill=none},
    tick label style={font=\scriptsize},
    label style={font=\scriptsize},
]
\addplot[
    mark=none,
    mark size=0.7pt,
    mark options={fill=blue!50,draw=blue!50},
    very thick,
    color=blue!50,
] table {
x y
100 0.4999
150 0.5
200 0.5
250 0.5
300 0.5
350 0.5
400 0.5
450 0.5
500 0.5
550 0.5
600 0.5
650 0.5
700 0.5
750 0.5
800 0.5
850 0.5
900 0.5
950 0.5
1000 0.5
1050 0.5
1100 0.5
1150 0.5
1200 0.5
1250 0.5
1300 0.5
1350 0.5
1400 0.5
1450 0.5
1500 0.5
1550 0.5
1600 0.5
1650 0.5
1700 0.5
1750 0.5
1800 0.5
1850 0.5
1900 0.5
1950 0.5
2000 0.5
2050 0.5
2100 0.5
2150 0.5
2200 0.5
2250 0.5
2300 0.5
2350 0.5
2400 0.5
2450 0.5
2500 0.5
2550 0.5
2600 0.5
2650 0.5
2700 0.5
2750 0.5
2800 0.5
2850 0.5
2900 0.5
2950 0.5
3000 0.5
3050 0.5
3100 0.5
3150 0.5
3200 0.5
3250 0.5
3300 0.5
3350 0.5
3400 0.5
3450 0.5
3500 0.5
3550 0.5
3600 0.5
3650 0.5
3700 0.5
3750 0.5
3800 0.5
3850 0.5
3900 0.5
3950 0.5
4000 0.5
4050 0.5
4100 0.5
4150 0.5
4200 0.5
4250 0.5
4300 0.5
4350 0.5
4400 0.5
4450 0.5
4500 0.5
4550 0.5
4600 0.5
4650 0.5
4700 0.5
4750 0.5
4800 0.5
4850 0.5
4900 0.5
4950 0.5
5000 0.5
};
\addplot[
    mark=none,
    mark size=0.7pt,
    mark options={fill=red!50,draw=red!50},
    thick,
    color=red!50,
] table {
x y
100 0.5488
150 0.546
200 0.5446
250 0.5437
300 0.5432
350 0.5428
400 0.5425
450 0.5422
500 0.542
550 0.5419
600 0.5418
650 0.5416
700 0.5416
750 0.5415
800 0.5414
850 0.5413
900 0.5413
950 0.5412
1000 0.5412
1050 0.5412
1100 0.5411
1150 0.5411
1200 0.5411
1250 0.541
1300 0.541
1350 0.541
1400 0.541
1450 0.5409
1500 0.5409
1550 0.5409
1600 0.5409
1650 0.5409
1700 0.5409
1750 0.5408
1800 0.5408
1850 0.5408
1900 0.5408
1950 0.5408
2000 0.5408
2050 0.5408
2100 0.5408
2150 0.5407
2200 0.5407
2250 0.5407
2300 0.5407
2350 0.5407
2400 0.5407
2450 0.5407
2500 0.5407
2550 0.5407
2600 0.5407
2650 0.5407
2700 0.5407
2750 0.5407
2800 0.5407
2850 0.5407
2900 0.5406
2950 0.5406
3000 0.5406
3050 0.5406
3100 0.5406
3150 0.5406
3200 0.5406
3250 0.5406
3300 0.5406
3350 0.5406
3400 0.5406
3450 0.5406
3500 0.5406
3550 0.5406
3600 0.5406
3650 0.5406
3700 0.5406
3750 0.5406
3800 0.5406
3850 0.5406
3900 0.5406
3950 0.5406
4000 0.5406
4050 0.5406
4100 0.5406
4150 0.5406
4200 0.5406
4250 0.5406
4300 0.5406
4350 0.5406
4400 0.5405
4450 0.5405
4500 0.5405
4550 0.5405
4600 0.5405
4650 0.5405
4700 0.5405
4750 0.5405
4800 0.5405
4850 0.5405
4900 0.5405
4950 0.5405
5000 0.5405
};
\addplot[
    mark=none,
    mark size=1.5pt,
    mark options={fill=orange!50,draw=orange!50},
    thick,
    color=orange!50,
] table {
x y
100 0.5004
150 0.5003
200 0.5002
250 0.5002
300 0.5001
350 0.5001
400 0.5001
450 0.5001
500 0.5001
550 0.5001
600 0.5001
650 0.5
700 0.5
750 0.5
800 0.5
850 0.5
900 0.5
950 0.5
1000 0.5
1050 0.5
1100 0.5
1150 0.5
1200 0.5
1250 0.5
1300 0.5
1350 0.5
1400 0.5
1450 0.5
1500 0.5
1550 0.5
1600 0.5
1650 0.5
1700 0.5
1750 0.5
1800 0.5
1850 0.5
1900 0.5
1950 0.5
2000 0.5
2050 0.5
2100 0.5
2150 0.5
2200 0.5
2250 0.5
2300 0.5
2350 0.5
2400 0.5
2450 0.5
2500 0.5
2550 0.5
2600 0.5
2650 0.5
2700 0.5
2750 0.5
2800 0.5
2850 0.5
2900 0.5
2950 0.5
3000 0.5
3050 0.5
3100 0.5
3150 0.5
3200 0.5
3250 0.5
3300 0.5
3350 0.5
3400 0.5
3450 0.5
3500 0.5
3550 0.5
3600 0.5
3650 0.5
3700 0.5
3750 0.5
3800 0.5
3850 0.5
3900 0.5
3950 0.5
4000 0.5
4050 0.5
4100 0.5
4150 0.5
4200 0.5
4250 0.5
4300 0.5
4350 0.5
4400 0.5
4450 0.5
4500 0.5
4550 0.5
4600 0.5
4650 0.5
4700 0.5
4750 0.5
4800 0.5
4850 0.5
4900 0.5
4950 0.5
5000 0.5
};
\addplot[
    mark=none,
    mark size=0.7pt,
    mark options={fill=teal!50,draw=teal!50},
    thick,
    color=teal!50,
] table {
x y
100 0.5016
150 0.5011
200 0.5008
250 0.5007
300 0.5006
350 0.5005
400 0.5004
450 0.5004
500 0.5004
550 0.5003
600 0.5003
650 0.5003
700 0.5003
750 0.5002
800 0.5002
850 0.5002
900 0.5002
950 0.5002
1000 0.5002
1050 0.5002
1100 0.5002
1150 0.5002
1200 0.5002
1250 0.5002
1300 0.5002
1350 0.5001
1400 0.5001
1450 0.5001
1500 0.5001
1550 0.5001
1600 0.5001
1650 0.5001
1700 0.5001
1750 0.5001
1800 0.5001
1850 0.5001
1900 0.5001
1950 0.5001
2000 0.5001
2050 0.5001
2100 0.5001
2150 0.5001
2200 0.5001
2250 0.5001
2300 0.5001
2350 0.5001
2400 0.5001
2450 0.5001
2500 0.5001
2550 0.5001
2600 0.5001
2650 0.5001
2700 0.5001
2750 0.5001
2800 0.5001
2850 0.5001
2900 0.5001
2950 0.5001
3000 0.5001
3050 0.5001
3100 0.5001
3150 0.5001
3200 0.5001
3250 0.5001
3300 0.5001
3350 0.5001
3400 0.5001
3450 0.5001
3500 0.5001
3550 0.5001
3600 0.5001
3650 0.5001
3700 0.5001
3750 0.5001
3800 0.5001
3850 0.5001
3900 0.5001
3950 0.5001
4000 0.5001
4050 0.5001
4100 0.5001
4150 0.5001
4200 0.5001
4250 0.5001
4300 0.5001
4350 0.5
4400 0.5
4450 0.5
4500 0.5
4550 0.5
4600 0.5
4650 0.5
4700 0.5
4750 0.5
4800 0.5
4850 0.5
4900 0.5
4950 0.5
5000 0.5
};
\end{axis}
\end{tikzpicture}
};
\node at (8.8,-5.5) {
\begin{tikzpicture}
\begin{axis}[
    width=9cm,
    height=6cm,
    xmin=4898, xmax=5002,
    ymin=0.49999, ymax=0.50005,
    xtick={4900,4925,4950,4975,5000},
    xticklabels={4900,4925,4950,4975,5000},
    ytick={0.49999,0.50000,0.50001,0.50002,0.50003,0.50004,0.50005},
    yticklabels={0.49999,0.50000,0.50001,0.50002,0.50003,0.50004,0.50005},
    grid=major,
    grid style={dashed,gray!30},
    legend pos=north west, 
    legend cell align={left},
    legend style={draw=none, fill=none},
    tick label style={font=\scriptsize},
    label style={font=\scriptsize},
]
\addplot[
    only marks, 
    mark=*,
    mark size=0.7pt,
    mark options={fill=blue!50,draw=blue!50},
] table {
x y
4900 0.5
4901 0.5
4902 0.5
4903 0.5
4904 0.5
4905 0.5
4906 0.5
4907 0.5
4908 0.5
4909 0.5
4910 0.5
4911 0.5
4912 0.5
4913 0.5
4914 0.5
4915 0.5
4916 0.5
4917 0.5
4918 0.5
4919 0.5
4920 0.5
4921 0.5
4922 0.5
4923 0.5
4924 0.5
4925 0.5
4926 0.5
4927 0.5
4928 0.5
4929 0.5
4930 0.5
4931 0.5
4932 0.5
4933 0.5
4934 0.5
4935 0.5
4936 0.5
4937 0.5
4938 0.5
4939 0.5
4940 0.5
4941 0.5
4942 0.5
4943 0.5
4944 0.5
4945 0.5
4946 0.5
4947 0.5
4948 0.5
4949 0.5
4950 0.5
4951 0.5
4952 0.5
4953 0.5
4954 0.5
4955 0.5
4956 0.5
4957 0.5
4958 0.5
4959 0.5
4960 0.5
4961 0.5
4962 0.5
4963 0.5
4964 0.5
4965 0.5
4966 0.5
4967 0.5
4968 0.5
4969 0.5
4970 0.5
4971 0.5
4972 0.5
4973 0.5
4974 0.5
4975 0.5
4976 0.5
4977 0.5
4978 0.5
4979 0.5
4980 0.5
4981 0.5
4982 0.5
4983 0.5
4984 0.5
4985 0.5
4986 0.5
4987 0.5
4988 0.5
4989 0.5
4990 0.5
4991 0.5
4992 0.5
4993 0.5
4994 0.5
4995 0.5
4996 0.5
4997 0.5
4998 0.5
4999 0.5
5000 0.5
};
\addplot[
    only marks,
    mark=*,
    mark size=0.7pt,
    mark options={fill=orange!50,draw=orange!50},
] table {
x y
4900 0.5000024
4901 0.5000024
4902 0.5000024
4903 0.5000024
4904 0.5000024
4905 0.5000024
4906 0.5000024
4907 0.5000024
4908 0.5000024
4909 0.5000024
4910 0.5000024
4911 0.5000024
4912 0.5000024
4913 0.5000024
4914 0.5000024
4915 0.5000024
4916 0.5000024
4917 0.5000024
4918 0.5000024
4919 0.5000024
4920 0.5000024
4921 0.5000024
4922 0.5000024
4923 0.5000024
4924 0.5000024
4925 0.5000024
4926 0.5000024
4927 0.5000024
4928 0.5000024
4929 0.5000024
4930 0.5000024
4931 0.5000023
4932 0.5000023
4933 0.5000023
4934 0.5000023
4935 0.5000023
4936 0.5000023
4937 0.5000023
4938 0.5000023
4939 0.5000023
4940 0.5000023
4941 0.5000023
4942 0.5000023
4943 0.5000023
4944 0.5000023
4945 0.5000023
4946 0.5000023
4947 0.5000023
4948 0.5000023
4949 0.5000023
4950 0.5000023
4951 0.5000023
4952 0.5000023
4953 0.5000023
4954 0.5000023
4955 0.5000023
4956 0.5000023
4957 0.5000023
4958 0.5000023
4959 0.5000023
4960 0.5000023
4961 0.5000023
4962 0.5000023
4963 0.5000023
4964 0.5000023
4965 0.5000023
4966 0.5000023
4967 0.5000023
4968 0.5000023
4969 0.5000023
4970 0.5000023
4971 0.5000023
4972 0.5000023
4973 0.5000023
4974 0.5000023
4975 0.5000023
4976 0.5000023
4977 0.5000023
4978 0.5000023
4979 0.5000023
4980 0.5000023
4981 0.5000023
4982 0.5000023
4983 0.5000023
4984 0.5000023
4985 0.5000023
4986 0.5000023
4987 0.5000023
4988 0.5000023
4989 0.5000023
4990 0.5000023
4991 0.5000023
4992 0.5000023
4993 0.5000023
4994 0.5000023
4995 0.5000023
4996 0.5000023
4997 0.5000023
4998 0.5000023
4999 0.5000023
5000 0.5000023
};
\addplot[
    only marks,
    mark=*,
    mark size=0.7pt,
    mark options={fill=teal!50,draw=teal!50},
] table {
x y
4900 0.5000445
4901 0.5000445
4902 0.5000445
4903 0.5000445
4904 0.5000445
4905 0.5000444
4906 0.5000444
4907 0.5000444
4908 0.5000444
4909 0.5000444
4910 0.5000444
4911 0.5000444
4912 0.5000444
4913 0.5000444
4914 0.5000444
4915 0.5000444
4916 0.5000443
4917 0.5000443
4918 0.5000443
4919 0.5000443
4920 0.5000443
4921 0.5000443
4922 0.5000443
4923 0.5000443
4924 0.5000443
4925 0.5000443
4926 0.5000443
4927 0.5000443
4928 0.5000442
4929 0.5000442
4930 0.5000442
4931 0.5000442
4932 0.5000442
4933 0.5000442
4934 0.5000442
4935 0.5000442
4936 0.5000442
4937 0.5000442
4938 0.5000442
4939 0.5000442
4940 0.5000442
4941 0.5000441
4942 0.5000441
4943 0.5000441
4944 0.5000441
4945 0.5000441
4946 0.5000441
4947 0.5000441
4948 0.5000441
4949 0.5000441
4950 0.5000441
4951 0.5000441
4952 0.5000441
4953 0.500044
4954 0.500044
4955 0.500044
4956 0.500044
4957 0.500044
4958 0.500044
4959 0.500044
4960 0.500044
4961 0.500044
4962 0.500044
4963 0.500044
4964 0.500044
4965 0.5000439
4966 0.5000439
4967 0.5000439
4968 0.5000439
4969 0.5000439
4970 0.5000439
4971 0.5000439
4972 0.5000439
4973 0.5000439
4974 0.5000439
4975 0.5000439
4976 0.5000439
4977 0.5000438
4978 0.5000438
4979 0.5000438
4980 0.5000438
4981 0.5000438
4982 0.5000438
4983 0.5000438
4984 0.5000438
4985 0.5000438
4986 0.5000438
4987 0.5000438
4988 0.5000438
4989 0.5000437
4990 0.5000437
4991 0.5000437
4992 0.5000437
4993 0.5000437
4994 0.5000437
4995 0.5000437
4996 0.5000437
4997 0.5000437
4998 0.5000437
4999 0.5000437
5000 0.5000437
};
\addplot[
    only marks,
    mark=star,
    mark size=1.5pt,
    mark options={fill=black!50,draw=black!50},
] table {
x y
4900 0.5000273
4910 0.5000272
4920 0.5000272
4930 0.5000271
4940 0.5000271
4950 0.500027
4960 0.500027
4970 0.5000269
4980 0.5000269
4990 0.5000268
5000 0.5000267
};
\end{axis}
\end{tikzpicture}
};

\end{tikzpicture}
\caption{VPT estimates of the fundamental field dimension at the NLSM critical point continued to $d=3$, from two through five loops. The horizontal axis is $N$ and the vertical axis is the scaling dimension. Colors distinguish the loop orders. Panel (c) connects every 50th data point. Gray stars in panel (d) show Pad\'{e} estimates from the large-$N$ expansion.}\label{fig:numeric-NLSM-field-all-loop}
\end{figure}
Figure (\ref{fig:numeric-NLSM-field-all-loop}) shows the behaviors of fundamental field dimension through two to five loops. It provides  the baseline for judging the resummation, and reveals how quantum corrections scale with the number of field components $N$. The two-loop, four-loop and five-loop curves approach the classical mean-field value $\Delta_n=1/2$ at strict large-$N$ limit, and the five-loop values lie close to the displayed large-$N$ benchmarks near $N=5000$. Sample data of $1/N$ expansion predictions is displayed in Fig.(\ref{fig:numeric-NLSM-field-all-loop}.d) as gray stars, showing a very small difference between perturbative results and the large-$N$ expansion result. The three-loop branch approaches a noticeably different value, showing that a smooth dependence on $N$ does not by itself establish convergence in loop order. At small $N$, particularly $N\leq 6$, the spread between loop orders is substantial. The estimates become more stable toward $N=10$, but they do not support precision determinations of the critical dimension in that range.

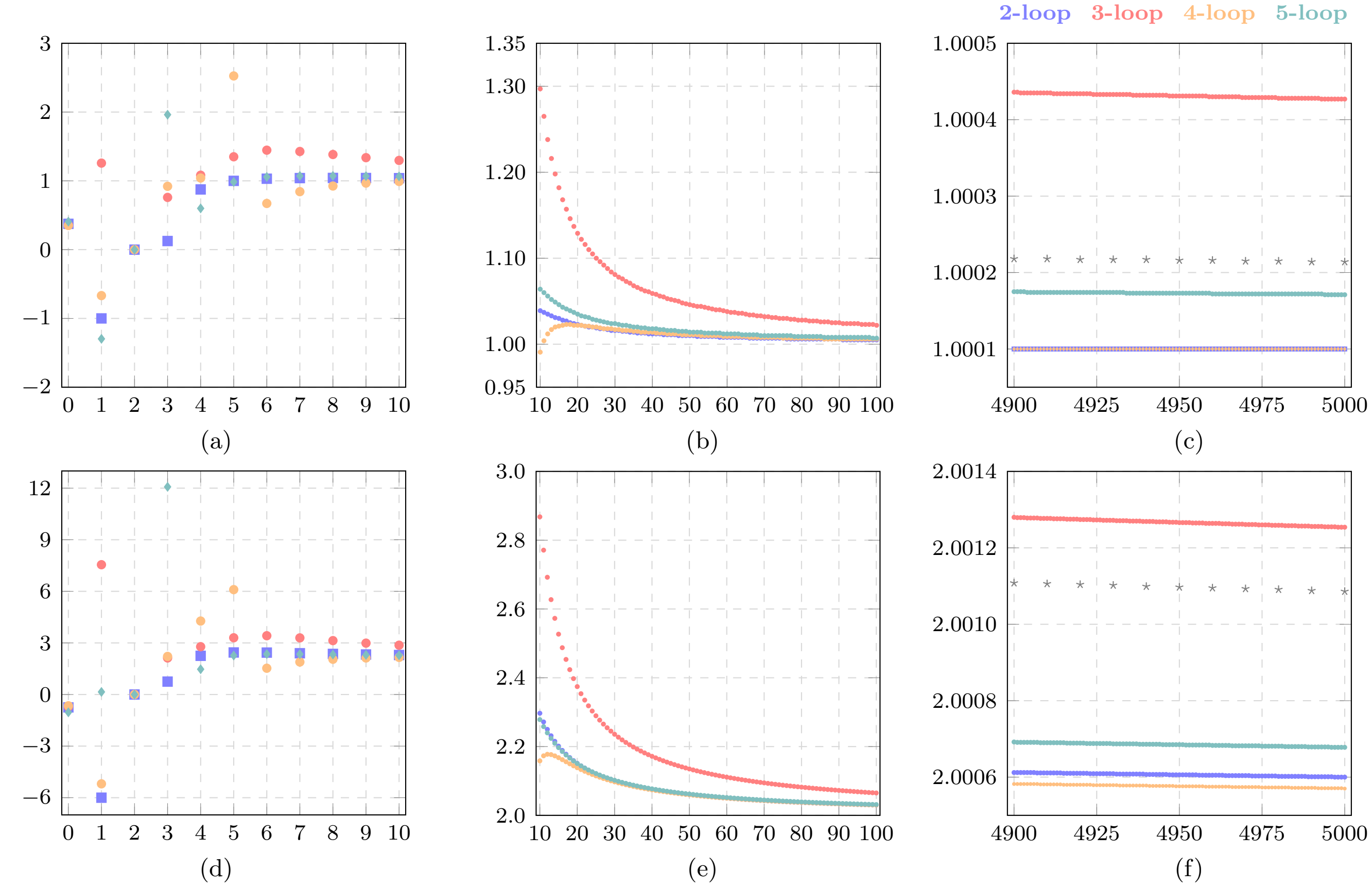
\begin{figure}
\centering
\begin{tikzpicture}
%
\node at (12.3,2.7) {{\bf \scriptsize \color{blue!50} 2-loop}~~{\bf \scriptsize \color{red!50} 3-loop}~~{\bf \scriptsize \color{orange!50} 4-loop}~~{\bf \scriptsize \color{teal!50} 5-loop}};
\node at (0,-2.8) {{\footnotesize (a)}};
\node at (6.25,-2.8) {{\footnotesize (b)}};
\node at (12.5,-2.8) {{\footnotesize (c)}};
\node at (0,-8.3) {{\footnotesize (d)}};
\node at (6.25,-8.3) {{\footnotesize (e)}};
\node at (12.5,-8.3) {{\footnotesize (f)}};
\node at (0,0) {
\begin{tikzpicture}
\begin{axis}[
    width=6cm,
    height=6cm,
    xmin=-0.2, xmax=10.2,
    ymin=-2, ymax=3,
    xtick={0,1,2,3,4,5,6,7,8,9,10},
    ytick={-2,-1,0,1,2,3},
    grid=major,
    grid style={dashed,gray!30},
    legend pos=north west, 
    legend cell align={left},
    legend style={draw=none, fill=none},
    tick label style={font=\scriptsize},
    label style={font=\scriptsize},
]
\addplot[
    only marks, 
    mark=square*,
    mark size=1.7pt,
    mark options={fill=blue!50,draw=blue!50},
] table {
x y
0 0.375
1 -1.0
2 0.0
3 0.125
4 0.875
5 1.0
6 1.031
7 1.04
8 1.042
9 1.041
10 1.039
};
\addplot[
    only marks,
    mark=*,
    mark size=1.5pt,
    mark options={fill=red!50,draw=red!50},
] table {
x y
0 0.3557
1 1.258
2 0.0
3 0.7592
4 1.082
5 1.35
6 1.446
7 1.427
8 1.383
9 1.337
10 1.297
};
\addplot[
    only marks,
    mark=*,
    mark size=1.5pt,
    mark options={fill=orange!50,draw=orange!50},
] table {
x y
0 0.3512
1 -0.6682
2 0.0
3 0.9205
4 1.041
5 2.525
6 0.6714
7 0.8429
8 0.9247
9 0.9672
10 0.9908
};
\addplot[
    only marks,
    mark=diamond*,
    mark size=1.5pt,
    mark options={fill=teal!50,draw=teal!50},
] table {
x y
0 0.4067
1 -1.297
2 0.0
3 1.962
4 0.5997
5 0.9843
6 1.057
7 1.071
8 1.072
9 1.068
10 1.064
};
\end{axis}
\end{tikzpicture}
};
\node at (6.08,0) {
\begin{tikzpicture}
\begin{axis}[
    width=6cm,
    height=6cm,
    xmin=9, xmax=101,
    ymin=0.95, ymax=1.35,
    xtick={10,20,30,40,50,60,70,80,90,100},
    ytick={0.95,1,1.1,1.2,1.3,1.35},
    yticklabels={0.95,1.00,1.10,1.20,1.30,1.35},    
    grid=major,
    grid style={dashed,gray!30},
    legend pos=north west, 
    legend cell align={left},
    legend style={draw=none, fill=none},
    tick label style={font=\scriptsize},
    label style={font=\scriptsize},
]
\addplot[
    only marks, 
    mark=*,
    mark size=0.7pt,
    mark options={fill=blue!50,draw=blue!50},
] table {
x y
10 1.039
11 1.037
12 1.035
13 1.033
14 1.031
15 1.03
16 1.028
17 1.027
18 1.025
19 1.024
20 1.023
21 1.022
22 1.021
23 1.02
24 1.02
25 1.019
26 1.018
27 1.018
28 1.017
29 1.016
30 1.016
31 1.016
32 1.015
33 1.015
34 1.014
35 1.014
36 1.013
37 1.013
38 1.013
39 1.012
40 1.012
41 1.012
42 1.012
43 1.011
44 1.011
45 1.011
46 1.011
47 1.01
48 1.01
49 1.01
50 1.01
51 1.01
52 1.009
53 1.009
54 1.009
55 1.009
56 1.009
57 1.009
58 1.008
59 1.008
60 1.008
61 1.008
62 1.008
63 1.008
64 1.008
65 1.008
66 1.007
67 1.007
68 1.007
69 1.007
70 1.007
71 1.007
72 1.007
73 1.007
74 1.007
75 1.007
76 1.006
77 1.006
78 1.006
79 1.006
80 1.006
81 1.006
82 1.006
83 1.006
84 1.006
85 1.006
86 1.006
87 1.006
88 1.006
89 1.006
90 1.006
91 1.005
92 1.005
93 1.005
94 1.005
95 1.005
96 1.005
97 1.005
98 1.005
99 1.005
100 1.005
};
\addplot[
    only marks,
    mark=*,
    mark size=0.7pt,
    mark options={fill=red!50,draw=red!50},
] table {
x y
10 1.297
11 1.265
12 1.238
13 1.216
14 1.198
15 1.182
16 1.168
17 1.157
18 1.146
19 1.137
20 1.129
21 1.122
22 1.116
23 1.11
24 1.105
25 1.1
26 1.096
27 1.092
28 1.088
29 1.084
30 1.081
31 1.078
32 1.076
33 1.073
34 1.071
35 1.068
36 1.066
37 1.064
38 1.062
39 1.061
40 1.059
41 1.058
42 1.056
43 1.055
44 1.053
45 1.052
46 1.051
47 1.05
48 1.048
49 1.047
50 1.046
51 1.045
52 1.044
53 1.044
54 1.043
55 1.042
56 1.041
57 1.04
58 1.04
59 1.039
60 1.038
61 1.037
62 1.037
63 1.036
64 1.036
65 1.035
66 1.034
67 1.034
68 1.033
69 1.033
70 1.032
71 1.032
72 1.031
73 1.031
74 1.03
75 1.03
76 1.03
77 1.029
78 1.029
79 1.028
80 1.028
81 1.028
82 1.027
83 1.027
84 1.027
85 1.026
86 1.026
87 1.026
88 1.025
89 1.025
90 1.025
91 1.024
92 1.024
93 1.024
94 1.024
95 1.024
96 1.023
97 1.023
98 1.023
99 1.023
100 1.022
};
\addplot[
    only marks,
    mark=*,
    mark size=0.7pt,
    mark options={fill=orange!50,draw=orange!50},
] table {
x y
10 0.9908
11 1.004
12 1.012
13 1.017
14 1.02
15 1.021
16 1.022
17 1.023
18 1.023
19 1.022
20 1.022
21 1.022
22 1.021
23 1.021
24 1.02
25 1.02
26 1.019
27 1.018
28 1.018
29 1.018
30 1.017
31 1.017
32 1.016
33 1.016
34 1.016
35 1.015
36 1.015
37 1.014
38 1.014
39 1.014
40 1.014
41 1.013
42 1.013
43 1.013
44 1.012
45 1.012
46 1.012
47 1.012
48 1.011
49 1.011
50 1.011
51 1.011
52 1.011
53 1.01
54 1.01
55 1.01
56 1.01
57 1.01
58 1.01
59 1.009
60 1.009
61 1.009
62 1.009
63 1.009
64 1.009
65 1.009
66 1.008
67 1.008
68 1.008
69 1.008
70 1.008
71 1.008
72 1.008
73 1.008
74 1.008
75 1.007
76 1.007
77 1.007
78 1.007
79 1.007
80 1.007
81 1.007
82 1.007
83 1.007
84 1.007
85 1.007
86 1.006
87 1.006
88 1.006
89 1.006
90 1.006
91 1.006
92 1.006
93 1.006
94 1.006
95 1.006
96 1.006
97 1.006
98 1.006
99 1.006
100 1.006
};
\addplot[
    only marks,
    mark=*,
    mark size=0.7pt,
    mark options={fill=teal!50,draw=teal!50},
] table {
x y
10 1.064
11 1.06
12 1.056
13 1.052
14 1.049
15 1.046
16 1.043
17 1.041
18 1.039
19 1.037
20 1.035
21 1.033
22 1.032
23 1.031
24 1.029
25 1.028
26 1.027
27 1.026
28 1.025
29 1.024
30 1.024
31 1.023
32 1.022
33 1.022
34 1.021
35 1.02
36 1.02
37 1.019
38 1.019
39 1.018
40 1.018
41 1.018
42 1.017
43 1.017
44 1.016
45 1.016
46 1.016
47 1.015
48 1.015
49 1.015
50 1.014
51 1.014
52 1.014
53 1.014
54 1.013
55 1.013
56 1.013
57 1.013
58 1.013
59 1.012
60 1.012
61 1.012
62 1.012
63 1.012
64 1.011
65 1.011
66 1.011
67 1.011
68 1.011
69 1.01
70 1.01
71 1.01
72 1.01
73 1.01
74 1.01
75 1.01
76 1.01
77 1.01
78 1.009
79 1.009
80 1.009
81 1.009
82 1.009
83 1.009
84 1.009
85 1.009
86 1.008
87 1.008
88 1.008
89 1.008
90 1.008
91 1.008
92 1.008
93 1.008
94 1.008
95 1.008
96 1.008
97 1.008
98 1.008
99 1.007
100 1.007
};
\end{axis}
\end{tikzpicture}
};
\node at (12,0) {
\begin{tikzpicture}
\begin{axis}[
    width=6cm,
    height=6cm,
    xmin=4898, xmax=5002,
    ymin=1.00005, ymax=1.0005,
    xtick={4900,4925,4950,4975,5000},
    xticklabels={4900,4925,4950,4975,5000},
    ytick={1.0001,1.0002,1.0003,1.0004,1.0005},
    yticklabels={1.0001,1.0002,1.0003,1.0004,1.0005},
    grid=major,
    grid style={dashed,gray!30},
    legend pos=north west, 
    legend cell align={left},
    legend style={draw=none, fill=none},
    tick label style={font=\scriptsize},
    label style={font=\scriptsize},
]
\addplot[
    only marks, 
    mark=square*,
    mark size=0.7pt,
    mark options={fill=blue!50,draw=blue!50},
] table {
x y
4900 1.0001
4901 1.0001
4902 1.0001
4903 1.0001
4904 1.0001
4905 1.0001
4906 1.0001
4907 1.0001
4908 1.0001
4909 1.0001
4910 1.0001
4911 1.0001
4912 1.0001
4913 1.0001
4914 1.0001
4915 1.0001
4916 1.0001
4917 1.0001
4918 1.0001
4919 1.0001
4920 1.0001
4921 1.0001
4922 1.0001
4923 1.0001
4924 1.0001
4925 1.0001
4926 1.0001
4927 1.0001
4928 1.0001
4929 1.0001
4930 1.0001
4931 1.0001
4932 1.0001
4933 1.0001
4934 1.0001
4935 1.0001
4936 1.0001
4937 1.0001
4938 1.0001
4939 1.0001
4940 1.0001
4941 1.0001
4942 1.0001
4943 1.0001
4944 1.0001
4945 1.0001
4946 1.0001
4947 1.0001
4948 1.0001
4949 1.0001
4950 1.0001
4951 1.0001
4952 1.0001
4953 1.0001
4954 1.0001
4955 1.0001
4956 1.0001
4957 1.0001
4958 1.0001
4959 1.0001
4960 1.0001
4961 1.0001
4962 1.0001
4963 1.0001
4964 1.0001
4965 1.0001
4966 1.0001
4967 1.0001
4968 1.0001
4969 1.0001
4970 1.0001
4971 1.0001
4972 1.0001
4973 1.0001
4974 1.0001
4975 1.0001
4976 1.0001
4977 1.0001
4978 1.0001
4979 1.0001
4980 1.0001
4981 1.0001
4982 1.0001
4983 1.0001
4984 1.0001
4985 1.0001
4986 1.0001
4987 1.0001
4988 1.0001
4989 1.0001
4990 1.0001
4991 1.0001
4992 1.0001
4993 1.0001
4994 1.0001
4995 1.0001
4996 1.0001
4997 1.0001
4998 1.0001
4999 1.0001
5000 1.0001
};
\addplot[
    only marks,
    mark=*,
    mark size=0.7pt,
    mark options={fill=red!50,draw=red!50},
] table {
x y
4900 1.000436
4901 1.000436
4902 1.000435
4903 1.000435
4904 1.000435
4905 1.000435
4906 1.000435
4907 1.000435
4908 1.000435
4909 1.000435
4910 1.000435
4911 1.000435
4912 1.000434
4913 1.000434
4914 1.000434
4915 1.000434
4916 1.000434
4917 1.000434
4918 1.000434
4919 1.000434
4920 1.000434
4921 1.000434
4922 1.000434
4923 1.000434
4924 1.000433
4925 1.000433
4926 1.000433
4927 1.000433
4928 1.000433
4929 1.000433
4930 1.000433
4931 1.000433
4932 1.000433
4933 1.000433
4934 1.000433
4935 1.000433
4936 1.000432
4937 1.000432
4938 1.000432
4939 1.000432
4940 1.000432
4941 1.000432
4942 1.000432
4943 1.000432
4944 1.000432
4945 1.000432
4946 1.000432
4947 1.000431
4948 1.000431
4949 1.000431
4950 1.000431
4951 1.000431
4952 1.000431
4953 1.000431
4954 1.000431
4955 1.000431
4956 1.000431
4957 1.000431
4958 1.000431
4959 1.00043
4960 1.00043
4961 1.00043
4962 1.00043
4963 1.00043
4964 1.00043
4965 1.00043
4966 1.00043
4967 1.00043
4968 1.00043
4969 1.000429
4970 1.000429
4971 1.000429
4972 1.000429
4973 1.000429
4974 1.000429
4975 1.000429
4976 1.000429
4977 1.000429
4978 1.000429
4979 1.000429
4980 1.000428
4981 1.000428
4982 1.000428
4983 1.000428
4984 1.000428
4985 1.000428
4986 1.000428
4987 1.000428
4988 1.000428
4989 1.000428
4990 1.000428
4991 1.000428
4992 1.000428
4993 1.000427
4994 1.000427
4995 1.000427
4996 1.000427
4997 1.000427
4998 1.000427
4999 1.000427
5000 1.000427
};
\addplot[
    only marks,
    mark=diamond*,
    mark size=0.5pt,
    mark options={fill=orange!50,draw=orange!50},
] table {
x y
4900 1.0001
4901 1.0001
4902 1.0001
4903 1.0001
4904 1.0001
4905 1.0001
4906 1.0001
4907 1.0001
4908 1.0001
4909 1.0001
4910 1.0001
4911 1.0001
4912 1.0001
4913 1.0001
4914 1.0001
4915 1.0001
4916 1.0001
4917 1.0001
4918 1.0001
4919 1.0001
4920 1.0001
4921 1.0001
4922 1.0001
4923 1.0001
4924 1.0001
4925 1.0001
4926 1.0001
4927 1.0001
4928 1.0001
4929 1.0001
4930 1.0001
4931 1.0001
4932 1.0001
4933 1.0001
4934 1.0001
4935 1.0001
4936 1.0001
4937 1.0001
4938 1.0001
4939 1.0001
4940 1.0001
4941 1.0001
4942 1.0001
4943 1.0001
4944 1.0001
4945 1.0001
4946 1.0001
4947 1.0001
4948 1.0001
4949 1.0001
4950 1.0001
4951 1.0001
4952 1.0001
4953 1.0001
4954 1.0001
4955 1.0001
4956 1.0001
4957 1.0001
4958 1.0001
4959 1.0001
4960 1.0001
4961 1.0001
4962 1.0001
4963 1.0001
4964 1.0001
4965 1.0001
4966 1.0001
4967 1.0001
4968 1.0001
4969 1.0001
4970 1.0001
4971 1.0001
4972 1.0001
4973 1.0001
4974 1.0001
4975 1.0001
4976 1.0001
4977 1.0001
4978 1.0001
4979 1.0001
4980 1.0001
4981 1.0001
4982 1.0001
4983 1.0001
4984 1.0001
4985 1.0001
4986 1.0001
4987 1.0001
4988 1.0001
4989 1.0001
4990 1.0001
4991 1.0001
4992 1.0001
4993 1.0001
4994 1.0001
4995 1.0001
4996 1.0001
4997 1.0001
4998 1.0001
4999 1.0001
5000 1.0001
};
\addplot[
    only marks,
    mark=*,
    mark size=0.7pt,
    mark options={fill=teal!50,draw=teal!50},
] table {
x y
4900 1.000175
4901 1.000175
4902 1.000175
4903 1.000175
4904 1.000174
4905 1.000174
4906 1.000174
4907 1.000174
4908 1.000174
4909 1.000174
4910 1.000174
4911 1.000174
4912 1.000174
4913 1.000174
4914 1.000174
4915 1.000174
4916 1.000174
4917 1.000174
4918 1.000174
4919 1.000174
4920 1.000174
4921 1.000174
4922 1.000174
4923 1.000174
4924 1.000174
4925 1.000174
4926 1.000174
4927 1.000174
4928 1.000174
4929 1.000174
4930 1.000174
4931 1.000174
4932 1.000174
4933 1.000174
4934 1.000173
4935 1.000173
4936 1.000173
4937 1.000173
4938 1.000173
4939 1.000173
4940 1.000173
4941 1.000173
4942 1.000173
4943 1.000173
4944 1.000173
4945 1.000173
4946 1.000173
4947 1.000173
4948 1.000173
4949 1.000173
4950 1.000173
4951 1.000173
4952 1.000173
4953 1.000173
4954 1.000173
4955 1.000173
4956 1.000173
4957 1.000173
4958 1.000173
4959 1.000173
4960 1.000172
4961 1.000172
4962 1.000172
4963 1.000172
4964 1.000172
4965 1.000172
4966 1.000172
4967 1.000172
4968 1.000172
4969 1.000172
4970 1.000172
4971 1.000172
4972 1.000172
4973 1.000172
4974 1.000172
4975 1.000172
4976 1.000172
4977 1.000172
4978 1.000172
4979 1.000172
4980 1.000172
4981 1.000172
4982 1.000172
4983 1.000172
4984 1.000172
4985 1.000172
4986 1.000172
4987 1.000172
4988 1.000172
4989 1.000172
4990 1.000172
4991 1.000172
4992 1.000172
4993 1.000172
4994 1.000171
4995 1.000171
4996 1.000171
4997 1.000171
4998 1.000171
4999 1.000171
5000 1.000171
};
\addplot[
    only marks,
    mark=star,
    mark size=1.5pt,
    mark options={fill=black!50,draw=black!50},
] table {
x y
4900 1.000218
4910 1.000218
4920 1.000217
4930 1.000217
4940 1.000217
4950 1.000216
4960 1.000216
4970 1.000215
4980 1.000215
4990 1.000214
5000 1.000214
};
\end{axis}
\end{tikzpicture}
};
%
\node at (0,-5.6) {
\begin{tikzpicture}
\begin{axis}[
    width=6cm,
    height=6cm,
    xmin=-0.2, xmax=10.2,
    ymin=-7, ymax=13,
    xtick={0,1,2,3,4,5,6,7,8,9,10},
    ytick={-6,-3,0,3,6,9,12},
    grid=major,
    grid style={dashed,gray!30},
    legend pos=north west, 
    legend cell align={left},
    legend style={draw=none, fill=none},
    tick label style={font=\scriptsize},
    label style={font=\scriptsize},
]
\addplot[
    only marks, 
    mark=square*,
    mark size=1.7pt,
    mark options={fill=blue!50,draw=blue!50},
] table {
x y
0 -0.75
1 -6.0
2 0.0
3 0.75
4 2.25
5 2.44444
6 2.4375
7 2.4
8 2.36111
9 2.32653
10 2.29688
};
\addplot[
    only marks,
    mark=*,
    mark size=1.5pt,
    mark options={fill=red!50,draw=red!50},
] table {
x y
0 -0.711323
1 7.54775
2 0.0
3 2.12585
4 2.78125
5 3.29945
6 3.41868
7 3.29296
8 3.13485
9 2.98781
10 2.8679
};
\addplot[
    only marks,
    mark=*,
    mark size=1.5pt,
    mark options={fill=orange!50,draw=orange!50},
] table {
x y
0 -0.655223
1 -5.19359
2 0.0
3 2.21477
4 4.27285
5 6.09914
6 1.52858
7 1.89036
8 2.04995
9 2.12401
10 2.15839
};
\addplot[
    only marks,
    mark=diamond*,
    mark size=1.5pt,
    mark options={fill=teal!50,draw=teal!50},
] table {
x y
0 -1.03534
1 0.149899
2 0.0
3 12.0746
4 1.4696
5 2.26597
6 2.34975
7 2.34557
8 2.32457
9 2.30091
10 2.27839
};
\end{axis}
\end{tikzpicture}
};
\node at (6.15,-5.5) {
\begin{tikzpicture}
\begin{axis}[
    width=6cm,
    height=6cm,
    xmin=9, xmax=101,
    ymin=2, ymax=3,
    xtick={10,20,30,40,50,60,70,80,90,100},
    ytick={2,2.2,2.4,2.6,2.8,3},
    yticklabels={2.0,2.2,2.4,2.6,2.8,3.0},    
    grid=major,
    grid style={dashed,gray!30},
    legend pos=north west, 
    legend cell align={left},
    legend style={draw=none, fill=none},
    tick label style={font=\scriptsize},
    label style={font=\scriptsize},
]
\addplot[
    only marks, 
    mark=*,
    mark size=0.7pt,
    mark options={fill=blue!50,draw=blue!50},
] table {
x y
10 2.29688
11 2.27161
12 2.25
13 2.23141
14 2.21528
15 2.20118
16 2.18878
17 2.17778
18 2.16797
19 2.15917
20 2.15124
21 2.14404
22 2.1375
23 2.13152
24 2.12603
25 2.12098
26 2.11632
27 2.112
28 2.10799
29 2.10425
30 2.10076
31 2.0975
32 2.09444
33 2.09157
34 2.08887
35 2.08632
36 2.08391
37 2.08163
38 2.07948
39 2.07743
40 2.07549
41 2.07364
42 2.07188
43 2.0702
44 2.06859
45 2.06706
46 2.0656
47 2.0642
48 2.06285
49 2.06157
50 2.06033
51 2.05914
52 2.058
53 2.0569
54 2.05584
55 2.05482
56 2.05384
57 2.05289
58 2.05198
59 2.05109
60 2.05024
61 2.04941
62 2.04861
63 2.04784
64 2.04709
65 2.04636
66 2.04565
67 2.04497
68 2.04431
69 2.04366
70 2.04304
71 2.04243
72 2.04184
73 2.04126
74 2.0407
75 2.04016
76 2.03963
77 2.03911
78 2.03861
79 2.03812
80 2.03764
81 2.03717
82 2.03672
83 2.03628
84 2.03584
85 2.03542
86 2.03501
87 2.0346
88 2.03421
89 2.03382
90 2.03344
91 2.03308
92 2.03272
93 2.03236
94 2.03202
95 2.03168
96 2.03135
97 2.03103
98 2.03071
99 2.0304
100 2.03009
};
\addplot[
    only marks,
    mark=*,
    mark size=0.7pt,
    mark options={fill=red!50,draw=red!50},
] table {
x y
10 2.8679
11 2.77108
12 2.69224
13 2.6272
14 2.57282
15 2.52681
16 2.48742
17 2.45336
18 2.42364
19 2.3975
20 2.37434
21 2.35369
22 2.33516
23 2.31845
24 2.3033
25 2.28951
26 2.27691
27 2.26535
28 2.2547
29 2.24487
30 2.23576
31 2.2273
32 2.21942
33 2.21207
34 2.20519
35 2.19874
36 2.19268
37 2.18697
38 2.18159
39 2.17651
40 2.17171
41 2.16716
42 2.16284
43 2.15874
44 2.15484
45 2.15112
46 2.14758
47 2.1442
48 2.14097
49 2.13788
50 2.13493
51 2.1321
52 2.12938
53 2.12677
54 2.12427
55 2.12186
56 2.11954
57 2.11731
58 2.11516
59 2.11309
60 2.11109
61 2.10916
62 2.1073
63 2.1055
64 2.10376
65 2.10207
66 2.10044
67 2.09886
68 2.09733
69 2.09584
70 2.0944
71 2.093
72 2.09164
73 2.09032
74 2.08904
75 2.0878
76 2.08659
77 2.08541
78 2.08426
79 2.08315
80 2.08206
81 2.081
82 2.07997
83 2.07896
84 2.07798
85 2.07702
86 2.07609
87 2.07518
88 2.07429
89 2.07342
90 2.07257
91 2.07174
92 2.07093
93 2.07014
94 2.06936
95 2.0686
96 2.06786
97 2.06713
98 2.06642
99 2.06573
100 2.06505
};
\addplot[
    only marks,
    mark=*,
    mark size=0.7pt,
    mark options={fill=orange!50,draw=orange!50},
] table {
x y
10 2.15839
11 2.17308
12 2.17757
13 2.17667
14 2.17292
15 2.16774
16 2.16191
17 2.15586
18 2.14986
19 2.14402
20 2.13844
21 2.13314
22 2.12813
23 2.12341
24 2.11897
25 2.11479
26 2.11087
27 2.10718
28 2.1037
29 2.10043
30 2.09734
31 2.09442
32 2.09166
33 2.08906
34 2.08659
35 2.08424
36 2.08202
37 2.07991
38 2.0779
39 2.07598
40 2.07415
41 2.07241
42 2.07074
43 2.06915
44 2.06763
45 2.06616
46 2.06476
47 2.06342
48 2.06213
49 2.06089
50 2.0597
51 2.05855
52 2.05745
53 2.05639
54 2.05536
55 2.05437
56 2.05341
57 2.05249
58 2.0516
59 2.05073
60 2.0499
61 2.04909
62 2.04831
63 2.04755
64 2.04681
65 2.0461
66 2.04541
67 2.04473
68 2.04408
69 2.04345
70 2.04283
71 2.04223
72 2.04165
73 2.04108
74 2.04053
75 2.03999
76 2.03947
77 2.03896
78 2.03846
79 2.03797
80 2.0375
81 2.03704
82 2.03659
83 2.03615
84 2.03572
85 2.0353
86 2.03489
87 2.03449
88 2.0341
89 2.03371
90 2.03334
91 2.03297
92 2.03261
93 2.03226
94 2.03192
95 2.03158
96 2.03125
97 2.03093
98 2.03061
99 2.0303
100 2.03
};
\addplot[
    only marks,
    mark=*,
    mark size=0.7pt,
    mark options={fill=teal!50,draw=teal!50},
] table {
x y
10 2.27839
11 2.25801
12 2.23987
13 2.2238
14 2.20956
15 2.1969
16 2.18561
17 2.17548
18 2.16637
19 2.15813
20 2.15065
21 2.14383
22 2.1376
23 2.13187
24 2.1266
25 2.12172
26 2.11721
27 2.11302
28 2.10911
29 2.10546
30 2.10205
31 2.09886
32 2.09585
33 2.09302
34 2.09036
35 2.08784
36 2.08546
37 2.08321
38 2.08107
39 2.07904
40 2.07711
41 2.07527
42 2.07351
43 2.07184
44 2.07024
45 2.06871
46 2.06725
47 2.06585
48 2.0645
49 2.06321
50 2.06198
51 2.06078
52 2.05964
53 2.05853
54 2.05747
55 2.05644
56 2.05546
57 2.0545
58 2.05358
59 2.05269
60 2.05182
61 2.05099
62 2.05018
63 2.0494
64 2.04864
65 2.04791
66 2.04719
67 2.0465
68 2.04583
69 2.04518
70 2.04454
71 2.04393
72 2.04333
73 2.04275
74 2.04218
75 2.04162
76 2.04109
77 2.04056
78 2.04005
79 2.03955
80 2.03907
81 2.03859
82 2.03813
83 2.03768
84 2.03724
85 2.03681
86 2.03639
87 2.03598
88 2.03557
89 2.03518
90 2.0348
91 2.03442
92 2.03405
93 2.03369
94 2.03334
95 2.033
96 2.03266
97 2.03233
98 2.032
99 2.03169
100 2.03137
};
\end{axis}
\end{tikzpicture}
};
\node at (12,-5.5) {
\begin{tikzpicture}
\begin{axis}[
    width=6cm,
    height=6cm,
    xmin=4898, xmax=5002,
    ymin=2.0005, ymax=2.0014,
    xtick={4900,4925,4950,4975,5000},
    xticklabels={4900,4925,4950,4975,5000},
    ytick={2.0006,2.0008,2.001,2.0012,2.0014},
    yticklabels={2.0006,2.0008,2.0010,2.0012,2.0014},
    grid=major,
    grid style={dashed,gray!30},
    legend pos=north west, 
    legend cell align={left},
    legend style={draw=none, fill=none},
    tick label style={font=\scriptsize},
    label style={font=\scriptsize},
]
\addplot[
    only marks, 
    mark=*,
    mark size=0.7pt,
    mark options={fill=blue!50,draw=blue!50},
] table {
x y
4900 2.000612
4901 2.000612
4902 2.000612
4903 2.000612
4904 2.000612
4905 2.000612
4906 2.000612
4907 2.000611
4908 2.000611
4909 2.000611
4910 2.000611
4911 2.000611
4912 2.000611
4913 2.000611
4914 2.000611
4915 2.00061
4916 2.00061
4917 2.00061
4918 2.00061
4919 2.00061
4920 2.00061
4921 2.00061
4922 2.00061
4923 2.000609
4924 2.000609
4925 2.000609
4926 2.000609
4927 2.000609
4928 2.000609
4929 2.000609
4930 2.000609
4931 2.000608
4932 2.000608
4933 2.000608
4934 2.000608
4935 2.000608
4936 2.000608
4937 2.000608
4938 2.000608
4939 2.000608
4940 2.000607
4941 2.000607
4942 2.000607
4943 2.000607
4944 2.000607
4945 2.000607
4946 2.000607
4947 2.000606
4948 2.000606
4949 2.000606
4950 2.000606
4951 2.000606
4952 2.000606
4953 2.000606
4954 2.000606
4955 2.000606
4956 2.000605
4957 2.000605
4958 2.000605
4959 2.000605
4960 2.000605
4961 2.000605
4962 2.000605
4963 2.000605
4964 2.000604
4965 2.000604
4966 2.000604
4967 2.000604
4968 2.000604
4969 2.000604
4970 2.000604
4971 2.000604
4972 2.000603
4973 2.000603
4974 2.000603
4975 2.000603
4976 2.000603
4977 2.000603
4978 2.000603
4979 2.000603
4980 2.000602
4981 2.000602
4982 2.000602
4983 2.000602
4984 2.000602
4985 2.000602
4986 2.000602
4987 2.000602
4988 2.000602
4989 2.000601
4990 2.000601
4991 2.000601
4992 2.000601
4993 2.000601
4994 2.000601
4995 2.000601
4996 2.000601
4997 2.0006
4998 2.0006
4999 2.0006
5000 2.0006
};
\addplot[
    only marks,
    mark=*,
    mark size=0.7pt,
    mark options={fill=red!50,draw=red!50},
] table {
x y
4900 2.00128
4901 2.001279
4902 2.001279
4903 2.001279
4904 2.001278
4905 2.001278
4906 2.001278
4907 2.001278
4908 2.001277
4909 2.001277
4910 2.001277
4911 2.001277
4912 2.001276
4913 2.001276
4914 2.001276
4915 2.001276
4916 2.001275
4917 2.001275
4918 2.001275
4919 2.001275
4920 2.001274
4921 2.001274
4922 2.001274
4923 2.001274
4924 2.001273
4925 2.001273
4926 2.001273
4927 2.001272
4928 2.001272
4929 2.001272
4930 2.001272
4931 2.001271
4932 2.001271
4933 2.001271
4934 2.001271
4935 2.00127
4936 2.00127
4937 2.00127
4938 2.00127
4939 2.001269
4940 2.001269
4941 2.001269
4942 2.001269
4943 2.001268
4944 2.001268
4945 2.001268
4946 2.001268
4947 2.001267
4948 2.001267
4949 2.001267
4950 2.001266
4951 2.001266
4952 2.001266
4953 2.001266
4954 2.001265
4955 2.001265
4956 2.001265
4957 2.001265
4958 2.001264
4959 2.001264
4960 2.001264
4961 2.001264
4962 2.001264
4963 2.001263
4964 2.001263
4965 2.001263
4966 2.001262
4967 2.001262
4968 2.001262
4969 2.001262
4970 2.001261
4971 2.001261
4972 2.001261
4973 2.001261
4974 2.00126
4975 2.00126
4976 2.00126
4977 2.00126
4978 2.001259
4979 2.001259
4980 2.001259
4981 2.001259
4982 2.001258
4983 2.001258
4984 2.001258
4985 2.001258
4986 2.001257
4987 2.001257
4988 2.001257
4989 2.001257
4990 2.001256
4991 2.001256
4992 2.001256
4993 2.001256
4994 2.001255
4995 2.001255
4996 2.001255
4997 2.001255
4998 2.001254
4999 2.001254
5000 2.001254
};
\addplot[
    only marks,
    mark=*,
    mark size=0.5pt,
    mark options={fill=orange!50,draw=orange!50},
] table {
x y
4900 2.000582
4901 2.000582
4902 2.000582
4903 2.000582
4904 2.000582
4905 2.000582
4906 2.000582
4907 2.000582
4908 2.000581
4909 2.000581
4910 2.000581
4911 2.000581
4912 2.000581
4913 2.000581
4914 2.000581
4915 2.00058
4916 2.00058
4917 2.00058
4918 2.00058
4919 2.00058
4920 2.00058
4921 2.00058
4922 2.00058
4923 2.00058
4924 2.000579
4925 2.000579
4926 2.000579
4927 2.000579
4928 2.000579
4929 2.000579
4930 2.000579
4931 2.000579
4932 2.000578
4933 2.000578
4934 2.000578
4935 2.000578
4936 2.000578
4937 2.000578
4938 2.000578
4939 2.000578
4940 2.000578
4941 2.000577
4942 2.000577
4943 2.000577
4944 2.000577
4945 2.000577
4946 2.000577
4947 2.000577
4948 2.000577
4949 2.000576
4950 2.000576
4951 2.000576
4952 2.000576
4953 2.000576
4954 2.000576
4955 2.000576
4956 2.000576
4957 2.000576
4958 2.000575
4959 2.000575
4960 2.000575
4961 2.000575
4962 2.000575
4963 2.000575
4964 2.000575
4965 2.000575
4966 2.000574
4967 2.000574
4968 2.000574
4969 2.000574
4970 2.000574
4971 2.000574
4972 2.000574
4973 2.000574
4974 2.000574
4975 2.000573
4976 2.000573
4977 2.000573
4978 2.000573
4979 2.000573
4980 2.000573
4981 2.000573
4982 2.000573
4983 2.000573
4984 2.000572
4985 2.000572
4986 2.000572
4987 2.000572
4988 2.000572
4989 2.000572
4990 2.000572
4991 2.000572
4992 2.000571
4993 2.000571
4994 2.000571
4995 2.000571
4996 2.000571
4997 2.000571
4998 2.000571
4999 2.000571
5000 2.00057
};
\addplot[
    only marks,
    mark=*,
    mark size=0.7pt,
    mark options={fill=teal!50,draw=teal!50},
] table {
x y
4900 2.000692
4901 2.000691
4902 2.000691
4903 2.000691
4904 2.000691
4905 2.000691
4906 2.000691
4907 2.000691
4908 2.00069
4909 2.00069
4910 2.00069
4911 2.00069
4912 2.00069
4913 2.00069
4914 2.00069
4915 2.00069
4916 2.000689
4917 2.000689
4918 2.000689
4919 2.000689
4920 2.000689
4921 2.000689
4922 2.000688
4923 2.000688
4924 2.000688
4925 2.000688
4926 2.000688
4927 2.000688
4928 2.000688
4929 2.000688
4930 2.000687
4931 2.000687
4932 2.000687
4933 2.000687
4934 2.000687
4935 2.000687
4936 2.000687
4937 2.000687
4938 2.000686
4939 2.000686
4940 2.000686
4941 2.000686
4942 2.000686
4943 2.000686
4944 2.000686
4945 2.000685
4946 2.000685
4947 2.000685
4948 2.000685
4949 2.000685
4950 2.000685
4951 2.000685
4952 2.000684
4953 2.000684
4954 2.000684
4955 2.000684
4956 2.000684
4957 2.000684
4958 2.000684
4959 2.000684
4960 2.000683
4961 2.000683
4962 2.000683
4963 2.000683
4964 2.000683
4965 2.000683
4966 2.000682
4967 2.000682
4968 2.000682
4969 2.000682
4970 2.000682
4971 2.000682
4972 2.000682
4973 2.000682
4974 2.000682
4975 2.000681
4976 2.000681
4977 2.000681
4978 2.000681
4979 2.000681
4980 2.000681
4981 2.000681
4982 2.00068
4983 2.00068
4984 2.00068
4985 2.00068
4986 2.00068
4987 2.00068
4988 2.00068
4989 2.000679
4990 2.000679
4991 2.000679
4992 2.000679
4993 2.000679
4994 2.000679
4995 2.000679
4996 2.000678
4997 2.000678
4998 2.000678
4999 2.000678
5000 2.000678
};
\addplot[
    only marks,
    mark=star,
    mark size=1.5pt,
    mark options={fill=black!50,draw=black!50},
] table {
x y
4900 2.001108
4910 2.001106
4920 2.001104
4930 2.001102
4940 2.001099
4950 2.001097
4960 2.001095
4970 2.001093
4980 2.001091
4990 2.001088
5000 2.001086
};
\end{axis}
\end{tikzpicture}
};
\end{tikzpicture}
\caption{VPT estimates of traceless symmetric tensor dimensions at the NLSM critical point continued to $d=3$. Panels (a)--(c) show the rank-2 operator $\phi^2$ and panels (d)--(f) the rank-4 operator $\phi^4$, from two through five loops. Gray stars in panels (c) and (f) show Pad\'{e} estimates from the large-$N$ expansion. Colors distinguish loop orders, and the horizontal axis is $N$.}\label{fig:numeric-NLSM-phi2-phi4-all-loop}
\end{figure}
Figure (\ref{fig:numeric-NLSM-phi2-phi4-all-loop}) displays the behaviors of $\phi^2$ and $\phi^4$ operator dimensions through two to five loops, showing the representation dependence of the resummation. Near $N=5000$, the estimates approach $\Delta_{\phi^2}=1$ and $\Delta_{\phi^4}=2$, while the rank-4 channel retains larger deviations over the intermediate-$N$ range. This is consistent with the larger group theory factors in eqn.(\ref{eqn:gamma-Q}) and matters physically because $y_Q=d-\Delta_{\phi^Q}$ determines the response to the corresponding anisotropy. The finite set of curves does not establish a general convergence law with rank or loop order, but it does show that the rank-4 sector is a more demanding diagnostic of the continuation to three dimensions. Again, the three-loop contribution is slightly away from other loop order contributions, but all of them are very close to the large-$N$ expansion predications. For small $N$, higher-loop corrections are substantial, and the series converges much more slowly.

\begin{figure}
\centering
\begin{tikzpicture}
%
\node at (12.2,2.7) {{\bf \scriptsize \color{blue!50} NLSM}~~{\bf \scriptsize \color{red!50} Quartic~Scalar~Theory}};
\node at (0.3,-0.8) {{\footnotesize (a)}};
\node at (9.5,-0.8) {{\footnotesize (b)}};
\node at (0.3,-4.3) {{\footnotesize (c)}};
\node at (9.5,-4.3) {{\footnotesize (d)}};
\node at (0.3,-7.8) {{\footnotesize (e)}};
\node at (9.5,-7.8) {{\footnotesize (f)}};
\node at (0,1.02) {
\begin{tikzpicture}
\begin{axis}[
    width=6cm,
    height=4cm,
    xmin=-0.2, xmax=10.2,
    ymin=-0.1, ymax=3,
    xtick={0,1,2,3,4,5,6,7,8,9,10},
    ytick={0,0.5,1,1.5,2,2.5,3.0},
    yticklabels={0,0.5,1.0,1.5,2.0,2.5,3.0},
    grid=major,
    grid style={dashed,gray!30},
    legend pos=north west, 
    legend cell align={left},
    legend style={draw=none, fill=none},
    tick label style={font=\scriptsize},
    label style={font=\scriptsize},
]
\addplot[
    only marks, 
    mark=*,
    mark size=1.7pt,
    mark options={fill=blue!50,draw=blue!50},
] table {
x y
0 0.3814
1 0.0
2 0.0
3 2.64
4 0.2623
5 0.4459
6 0.4889
7 0.5023
8 0.5071
9 0.5089
10 0.5095
};
\addplot[
    only marks,
    mark=diamond*,
    mark size=1.5pt,
    mark options={fill=red!50,draw=red!50},
] table {
x y
0 0.514594
1 0.516956
2 0.517813
3 0.517819
4 0.517353
5 0.516644
6 0.515824
7 0.51497
8 0.514129
9 0.513323
10 0.512564
};
\end{axis}
\end{tikzpicture}
};
\node at (9,1) {
\begin{tikzpicture}
\begin{axis}[
    width=12cm,
    height=4cm,
    xmin=0, xmax=1010,
    ymin=0.499, ymax=0.51,
    xtick={10,100,200,300,400,500,600,700,800,900,1000},
    ytick={0.5,0.502,0.504,0.506,0.508,0.51},
    yticklabels={0.500,0.502,0.504,0.506,0.508,0.510},
    grid=major,
    grid style={dashed,gray!30},
    legend pos=north west, 
    legend cell align={left},
    legend style={draw=none, fill=none},
    tick label style={font=\scriptsize},
    label style={font=\scriptsize},
]
\addplot[
    mark=none,
    mark size=0.7pt,
    mark options={fill=blue!50,draw=blue!50},
    very thick,
    color=blue!50,    
] table {
x y
10 0.509485
20 0.506672
30 0.504706
40 0.503628
50 0.502957
60 0.5025
70 0.502169
80 0.501918
90 0.501721
100 0.501562
110 0.50143
120 0.501321
130 0.501227
140 0.501146
150 0.501076
160 0.501014
170 0.500959
180 0.500911
190 0.500867
200 0.500827
210 0.500791
220 0.500758
230 0.500728
240 0.5007
250 0.500674
260 0.500651
270 0.500629
280 0.500608
290 0.500589
300 0.500571
310 0.500554
320 0.500539
330 0.500524
340 0.50051
350 0.500496
360 0.500484
370 0.500472
380 0.500461
390 0.50045
400 0.50044
410 0.50043
420 0.500421
430 0.500412
440 0.500403
450 0.500395
460 0.500387
470 0.50038
480 0.500372
490 0.500366
500 0.500359
510 0.500353
520 0.500346
530 0.50034
540 0.500335
550 0.500329
560 0.500324
570 0.500319
580 0.500314
590 0.500309
600 0.500304
610 0.5003
620 0.500295
630 0.500291
640 0.500287
650 0.500283
660 0.500279
670 0.500275
680 0.500271
690 0.500268
700 0.500264
710 0.500261
720 0.500258
730 0.500254
740 0.500251
750 0.500248
760 0.500245
770 0.500242
780 0.50024
790 0.500237
800 0.500234
810 0.500232
820 0.500229
830 0.500226
840 0.500224
850 0.500222
860 0.500219
870 0.500217
880 0.500215
890 0.500212
900 0.50021
910 0.500208
920 0.500206
930 0.500204
940 0.500202
950 0.5002
960 0.500198
970 0.500196
980 0.500195
990 0.500193
1000 0.500191
};
\addplot[
    mark=none,
    mark size=0.7pt,
    mark options={fill=red!50,draw=red!50},
    very thick,
    color=red!50,
] table {
x y
10 0.512564
20 0.50754
30 0.505207
40 0.50394
50 0.503159
60 0.502633
70 0.502257
80 0.501974
90 0.501755
100 0.50158
110 0.501437
120 0.501318
130 0.501217
140 0.501131
150 0.501056
160 0.500991
170 0.500933
180 0.500882
190 0.500836
200 0.500794
210 0.500757
220 0.500723
230 0.500692
240 0.500664
250 0.500637
260 0.500613
270 0.500591
280 0.50057
290 0.50055
300 0.500532
310 0.500515
320 0.500499
330 0.500484
340 0.50047
350 0.500457
360 0.500444
370 0.500433
380 0.500421
390 0.500411
400 0.5004
410 0.500391
420 0.500382
430 0.500373
440 0.500364
450 0.500356
460 0.500349
470 0.500341
480 0.500334
490 0.500328
500 0.500321
510 0.500315
520 0.500309
530 0.500303
540 0.500297
550 0.500292
560 0.500287
570 0.500282
580 0.500277
590 0.500272
600 0.500268
610 0.500264
620 0.500259
630 0.500255
640 0.500251
650 0.500247
660 0.500244
670 0.50024
680 0.500237
690 0.500233
700 0.50023
710 0.500227
720 0.500224
730 0.500221
740 0.500218
750 0.500215
760 0.500212
770 0.500209
780 0.500206
790 0.500204
800 0.500201
810 0.500199
820 0.500196
830 0.500194
840 0.500192
850 0.50019
860 0.500187
870 0.500185
880 0.500183
890 0.500181
900 0.500179
910 0.500177
920 0.500175
930 0.500173
940 0.500171
950 0.50017
960 0.500168
970 0.500166
980 0.500164
990 0.500163
1000 0.500161
};
\end{axis}
\end{tikzpicture}
};
\node at (-0.05,-2.48) {
\begin{tikzpicture}
\begin{axis}[
    width=6cm,
    height=4cm,
    xmin=-0.2, xmax=10.2,
    ymin=-1.5, ymax=2.5,
    xtick={0,1,2,3,4,5,6,7,8,9,10},
    ytick={-1,-0.5,0,0.5,1,1.5,2,2.5,3},
    yticklabels={-1.0,-0.5,0,0.5,1.0,1.5,2.0,2.5,3.0},
    grid=major,
    grid style={dashed,gray!30},
    legend pos=north west, 
    legend cell align={left},
    legend style={draw=none, fill=none},
    tick label style={font=\scriptsize},
    label style={font=\scriptsize},
]
\addplot[
    only marks, 
    mark=*,
    mark size=1.7pt,
    mark options={fill=blue!50,draw=blue!50},
] table {
x y
0 0.4067
1 -1.297
2 0.0
3 1.962
4 0.5997
5 0.9843
6 1.057
7 1.071
8 1.072
9 1.068
10 1.064
};
\addplot[
    only marks,
    mark=diamond*,
    mark size=1.5pt,
    mark options={fill=red!50,draw=red!50},
] table {
x y
0 1.30569
1 1.26996
2 1.23929
3 1.2131
4 1.19076
5 1.17167
6 1.15532
7 1.14142
8 1.12971
9 1.11966
10 1.11094
};
\end{axis}
\end{tikzpicture}
};
\node at (9.08,-2.5) {
\begin{tikzpicture}
\begin{axis}[
    width=12cm,
    height=4cm,
    xmin=0, xmax=1010,
    ymin=0.99, ymax=1.12,
    xtick={10,100,200,300,400,500,600,700,800,900,1000},
    ytick={1,1.02,1.04,1.06,1.08,1.1,1.12},
    yticklabels={1.00,1.02,1.04,1.06,1.08,1.10,1.12},
    grid=major,
    grid style={dashed,gray!30},
    legend pos=north west, 
    legend cell align={left},
    legend style={draw=none, fill=none},
    tick label style={font=\scriptsize},
    label style={font=\scriptsize},
]
\addplot[
    mark=none,
    mark size=0.7pt,
    mark options={fill=blue!50,draw=blue!50},
    very thick,
    color=blue!50,    
] table {
x y
10 1.06402
20 1.03504
30 1.02371
40 1.01792
50 1.01441
60 1.01207
70 1.01039
80 1.00912
90 1.00814
100 1.00734
110 1.0067
120 1.00616
130 1.0057
140 1.0053
150 1.00496
160 1.00466
170 1.0044
180 1.00416
190 1.00395
200 1.00376
210 1.00358
220 1.00343
230 1.00328
240 1.00315
250 1.00303
260 1.00292
270 1.00282
280 1.00272
290 1.00263
300 1.00254
310 1.00246
320 1.00239
330 1.00232
340 1.00226
350 1.00219
360 1.00214
370 1.00208
380 1.00203
390 1.00198
400 1.00193
410 1.00188
420 1.00184
430 1.0018
440 1.00176
450 1.00172
460 1.00169
470 1.00165
480 1.00162
490 1.00159
500 1.00156
510 1.00153
520 1.0015
530 1.00147
540 1.00145
550 1.00142
560 1.0014
570 1.00137
580 1.00135
590 1.00133
600 1.00131
610 1.00129
620 1.00127
630 1.00125
640 1.00123
650 1.00121
660 1.00119
670 1.00118
680 1.00116
690 1.00114
700 1.00113
710 1.00111
720 1.0011
730 1.00108
740 1.00107
750 1.00106
760 1.00104
770 1.00103
780 1.00102
790 1.001
800 1.00099
810 1.00098
820 1.00097
830 1.00096
840 1.00095
850 1.00094
860 1.00093
870 1.00092
880 1.00091
890 1.0009
900 1.00089
910 1.00088
920 1.00087
930 1.00086
940 1.00085
950 1.00084
960 1.00083
970 1.00083
980 1.00082
990 1.00081
1000 1.0008
};
\addplot[
    mark=none,
    mark size=0.7pt,
    mark options={fill=red!50,draw=red!50},
    very thick,
    color=red!50,
] table {
x y
10 1.11094
20 1.06271
30 1.04304
40 1.03261
50 1.02621
60 1.02189
70 1.0188
80 1.01647
90 1.01465
100 1.0132
110 1.01201
120 1.01102
130 1.01018
140 1.00946
150 1.00883
160 1.00829
170 1.0078
180 1.00737
190 1.00699
200 1.00664
210 1.00633
220 1.00605
230 1.00578
240 1.00555
250 1.00533
260 1.00512
270 1.00494
280 1.00476
290 1.0046
300 1.00445
310 1.0043
320 1.00417
330 1.00405
340 1.00393
350 1.00382
360 1.00371
370 1.00361
380 1.00352
390 1.00343
400 1.00334
410 1.00326
420 1.00318
430 1.00311
440 1.00304
450 1.00297
460 1.00291
470 1.00285
480 1.00279
490 1.00273
500 1.00268
510 1.00263
520 1.00258
530 1.00253
540 1.00248
550 1.00244
560 1.00239
570 1.00235
580 1.00231
590 1.00227
600 1.00223
610 1.0022
620 1.00216
630 1.00213
640 1.0021
650 1.00206
660 1.00203
670 1.002
680 1.00197
690 1.00194
700 1.00192
710 1.00189
720 1.00186
730 1.00184
740 1.00181
750 1.00179
760 1.00176
770 1.00174
780 1.00172
790 1.0017
800 1.00168
810 1.00166
820 1.00164
830 1.00162
840 1.0016
850 1.00158
860 1.00156
870 1.00154
880 1.00152
890 1.00151
900 1.00149
910 1.00148
920 1.00146
930 1.00144
940 1.00143
950 1.00141
960 1.0014
970 1.00138
980 1.00137
990 1.00136
1000 1.00134
};
\end{axis}
\end{tikzpicture}
};
\node at (0.05,-6.08) {
\begin{tikzpicture}
\begin{axis}[
    width=6cm,
    height=4cm,
    xmin=-0.2, xmax=10.2,
    ymin=-2, ymax=13,
    xtick={0,1,2,3,4,5,6,7,8,9,10},
    ytick={-2,0,2,4,6,8,10,12},
    yticklabels={-2,0,2,4,6,8,10,12},
    grid=major,
    grid style={dashed,gray!30},
    legend pos=north west, 
    legend cell align={left},
    legend style={draw=none, fill=none},
    tick label style={font=\scriptsize},
    label style={font=\scriptsize},
]
\addplot[
    only marks, 
    mark=*,
    mark size=1.7pt,
    mark options={fill=blue!50,draw=blue!50},
] table {
x y
0 -1.03534
1 0.149899
2 0.0
3 12.0746
4 1.4696
5 2.26597
6 2.34975
7 2.34557
8 2.32457
9 2.30091
10 2.27839
};
\addplot[
    only marks,
    mark=diamond*,
    mark size=1.5pt,
    mark options={fill=red!50,draw=red!50},
] table {
x y
0 3.37722
1 3.23051
2 3.10398
3 2.99468
4 2.9001
5 2.81808
6 2.74678
7 2.68461
8 2.63026
9 2.58373
10 2.54338
};
\end{axis}
\end{tikzpicture}
};
\node at (9.16,-6) {
\begin{tikzpicture}
\begin{axis}[
    width=12cm,
    height=4cm,
    xmin=0, xmax=1010,
    ymin=1.95, ymax=2.6,
    xtick={10,100,200,300,400,500,600,700,800,900,1000},
    ytick={2,2.1,2.2,2.3,2.4,2.5,2.6},
    yticklabels={2.0,2.1,2.2,2.3,2.4,2.5,2.6},
    grid=major,
    grid style={dashed,gray!30},
    legend pos=north west, 
    legend cell align={left},
    legend style={draw=none, fill=none},
    tick label style={font=\scriptsize},
    label style={font=\scriptsize},
]
\addplot[
    mark=none,
    mark size=0.7pt,
    mark options={fill=blue!50,draw=blue!50},
    very thick,
    color=blue!50,    
] table {
x y
10 2.27839
20 2.15065
30 2.10205
40 2.07711
50 2.06198
60 2.05182
70 2.04454
80 2.03907
90 2.0348
100 2.03137
110 2.02857
120 2.02623
130 2.02424
140 2.02254
150 2.02107
160 2.01977
170 2.01863
180 2.01761
190 2.0167
200 2.01588
210 2.01514
220 2.01446
230 2.01385
240 2.01328
250 2.01276
260 2.01228
270 2.01183
280 2.01142
290 2.01103
300 2.01067
310 2.01033
320 2.01002
330 2.00972
340 2.00944
350 2.00917
360 2.00892
370 2.00869
380 2.00846
390 2.00825
400 2.00805
410 2.00786
420 2.00767
430 2.0075
440 2.00733
450 2.00717
460 2.00702
470 2.00687
480 2.00673
490 2.0066
500 2.00647
510 2.00634
520 2.00622
530 2.00611
540 2.006
550 2.00589
560 2.00579
570 2.00569
580 2.00559
590 2.0055
600 2.00541
610 2.00532
620 2.00524
630 2.00516
640 2.00508
650 2.005
660 2.00493
670 2.00486
680 2.00479
690 2.00472
700 2.00465
710 2.00459
720 2.00453
730 2.00446
740 2.00441
750 2.00435
760 2.00429
770 2.00424
780 2.00418
790 2.00413
800 2.00408
810 2.00403
820 2.00398
830 2.00394
840 2.00389
850 2.00385
860 2.0038
870 2.00376
880 2.00372
890 2.00368
900 2.00364
910 2.0036
920 2.00356
930 2.00352
940 2.00349
950 2.00345
960 2.00342
970 2.00338
980 2.00335
990 2.00331
1000 2.00328
};
\addplot[
    mark=none,
    mark size=0.7pt,
    mark options={fill=red!50,draw=red!50},
    very thick,
    color=red!50,
] table {
x y
10 2.54338
20 2.31583
30 2.21984
40 2.16795
50 2.1357
60 2.1138
70 2.09797
80 2.08602
90 2.07668
100 2.06917
110 2.06301
120 2.05786
130 2.0535
140 2.04974
150 2.04649
160 2.04364
170 2.04112
180 2.03887
190 2.03686
200 2.03505
210 2.03341
220 2.03191
230 2.03055
240 2.02929
250 2.02814
260 2.02707
270 2.02608
280 2.02516
290 2.02431
300 2.02351
310 2.02276
320 2.02206
330 2.0214
340 2.02078
350 2.02019
360 2.01964
370 2.01911
380 2.01862
390 2.01814
400 2.01769
410 2.01727
420 2.01686
430 2.01647
440 2.0161
450 2.01575
460 2.01541
470 2.01508
480 2.01477
490 2.01447
500 2.01419
510 2.01391
520 2.01365
530 2.01339
540 2.01314
550 2.01291
560 2.01268
570 2.01246
580 2.01225
590 2.01204
600 2.01184
610 2.01165
620 2.01146
630 2.01128
640 2.0111
650 2.01094
660 2.01077
670 2.01061
680 2.01046
690 2.0103
700 2.01016
710 2.01002
720 2.00988
730 2.00974
740 2.00961
750 2.00949
760 2.00936
770 2.00924
780 2.00912
790 2.00901
800 2.0089
810 2.00879
820 2.00868
830 2.00858
840 2.00847
850 2.00838
860 2.00828
870 2.00818
880 2.00809
890 2.008
900 2.00791
910 2.00783
920 2.00774
930 2.00766
940 2.00758
950 2.0075
960 2.00742
970 2.00734
980 2.00727
990 2.0072
1000 2.00712
};
\end{axis}
\end{tikzpicture}
};
\node at (14,1.75) {$\Delta_{\phi}$};
\node at (14,-1.75) {$\Delta_{\phi^2}$};
\node at (14,-5.25) {$\Delta_{\phi^4}$};
\end{tikzpicture}
\caption{Five-loop VPT comparison at $d=3$ between the NLSM critical point and the Wilson-Fisher point of the quartic scalar theory. Panels (a) and (b) show the fundamental field. Panels (c) and (d) show the traceless symmetric rank-2 operator, and panels (e) and (f) show the traceless symmetric rank-4 operator. The horizontal axis is $N$ and the vertical axis is the scaling dimension. Panels (b), (d), and (f) connect every 10th data point.} \label{fig:numeric-NLSM-vs-quartic}
\end{figure}
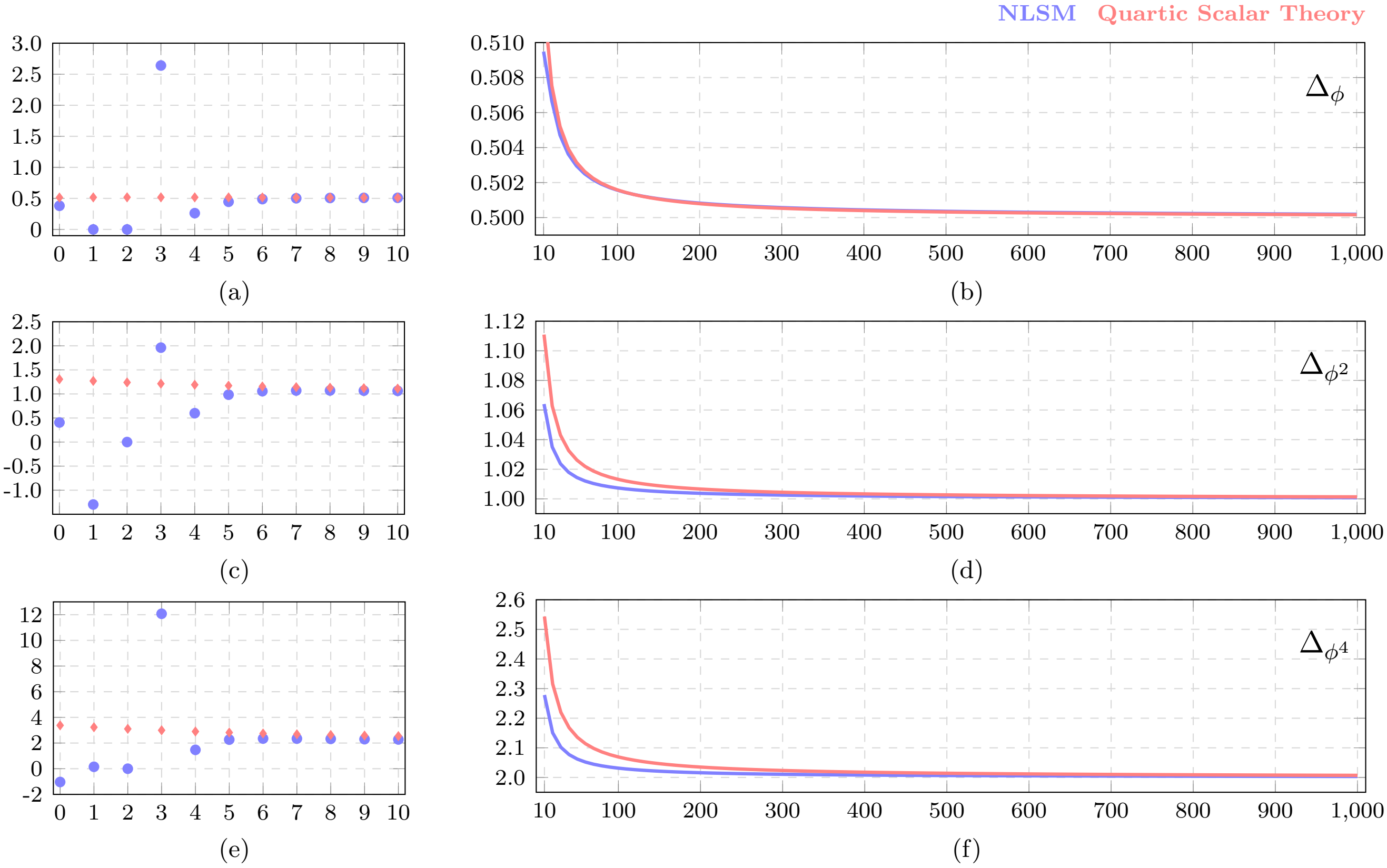
Figure (\ref{fig:numeric-NLSM-vs-quartic}) provides a quantitative comparison of critical scaling dimensions between perturbative descriptions of $d=2+\varepsilon$ NLSM and $d=4-\varepsilon$ quartic scalar theory, after five-loop VPT resummation to $d=3$. Their numerical differences decrease at large $N$, with a pronounced dependence on operator rank at smaller $N$. For $N>10$, the fundamental field dimensions are already close, whereas the rank-2 and rank-4 estimates remain visible differences. At $N=1000$, the rank-4 values for two theories are $2.00328$ and $2.00712$, a relative difference of about $1.9\times10^{-3}$. This difference is at the per-mille scale and is the largest of the three channels. The trend is consistent with the common large-$N$ description of these observables \cite{Moshe:2003xn,Henriksson:2022rnm}. At finite $N$, the residual differences are relevant to the $O(N)$ universality question, but they must be assessed together with the loop-order spread and the branch sensitivity documented above. The present comparison supports neither a controlled error bound for each resummed dimension nor a test of the protected differential form sector discussed in \cite{DeCesare:2025ukl,DeCesare:2026dwm}. It therefore does not establish distinct universality classes at finite $N$, just as agreement in a few dimensions at large $N$ does not establish equality of the full operator spectra. Its contribution is a new, independently computed perturbative order against which competing resummations and non-perturbative results can be tested.

It is worth noting that, most existing NLSM results beyond two loops rely on implicit or explicit large-$N$ consistency conditions as an input, rather than fully independent diagrammatic computations. This introduces a degree of circularity into earlier comparisons, as part of the apparent large-$N$ agreement is built into the calculation by construction. The five-loop calculation presented in this work is carried out fully independently, therefore our results provide an unbiased verification for the comparison.

\section{Conclusion}
\label{sec:conclusion}

We studied the five-loop renormalization of $O(N)$ nonlinear sigma model in two-dimensional Euclidean space within $\overline{\mbox{MS}}$ scheme. The perturbative computation is performed by massive vacuum bubble method. A major challenge of this method is the five-loop massive bubble integrals. We compute these integrals via IBP based \verb!FIRE6! package and evaluate master integrals by the powerful \texttt{AMFlow} package with high numerical precisions. The renormalization factors are then derived from numeric data by PSLQ algorithm. We have obtained analytic five-loop expressions for the beta function, the anomalous dimensions of the fundamental field and general rank-$Q$ traceless symmetric tensor operators. These results represent a remarkable breakthrough for the perturbative NLSM renormalization, after almost forty years stuck at the four-loop order. Variational perturbation theory is adopted as resummation method to generate numeric predications for scaling dimensions at fixed point in $d=3$, and a comparison between NLSM and quartic scalar theory has been discussed. This three-dimensional VPT comparison approaches the expected large-$N$ limits, but remains sensitive to truncation and branch selection at small $N$. It sharpens the comparison of the $2+\varepsilon$ and $4-\varepsilon$ expansions without, by itself, deciding whether their full fixed point spectra define the same CFT. These findings provide a quantitative foundation for understanding the structure of $O(N)$ critical phenomena and the relation between different perturbative expansion schemes.

Methods described in this paper can be generalized to six-loop NLSM renormalization in principle. However, the IBP computation seems to be a big challenge at present for six-loop massive bubble integrals. We hope the recently {\sl AI for Physics} campaign can speed up the evolution of IBP implementation for higher loop order integrals in the near future. At the present order, comparing resummation prescriptions and propagating branch ambiguities would help quantify the uncertainty of the small-$N$ estimates. Extending the calculation to operators with derivatives would address sectors more directly connected to the protected operator question and to NLSM stability \cite{Derkachov:1997gc,Manashov:2017xtt,DeCesare:2026dwm}. Comparisons with lattice and conformal bootstrap results, particularly for $N=3$ and its anisotropy perturbations \cite{Chester:2020iyt}, offer a concrete route from the new UV data to a sharper understanding of physical critical behavior.

\section*{Acknowledgments}

We thank Ruizhen Huang and Wei Zhu for insightful discussions. Zhi-Feng Liu is supported by the National Natural Science Foundation of China (No. 12575078, 12647102 and 12247103). This work is supported by the Science Challenge Project (No. TZ2025012), and NSAF No.U2330401.

\appendix

\bibliographystyle{JHEP}
\bibliography{NLSM5loopsVer2.0.bbl}

\providecommand{\href}[2]{#2}\begingroup\raggedright\begin{thebibliography}{10}

\bibitem{Polyakov:1975rr}
A.~M. Polyakov, {\it {Interaction of Goldstone Particles in Two-Dimensions.
  Applications to Ferromagnets and Massive Yang-Mills Fields}},  {\em Phys.
  Lett. B} {\bf 59} (1975) 79--81.

\bibitem{Brezin:1975sq}
E.~Brezin and J.~Zinn-Justin, {\it {Renormalization of the nonlinear sigma
  model in 2 + epsilon dimensions. Application to the Heisenberg
  ferromagnets}},  {\em Phys. Rev. Lett.} {\bf 36} (1976) 691--694.

\bibitem{Brezin:1976qa}
E.~Brezin and J.~Zinn-Justin, {\it {Spontaneous Breakdown of Continuous
  Symmetries Near Two-Dimensions}},  {\em Phys. Rev. B} {\bf 14} (1976) 3110.

\bibitem{Bardeen:1976zh}
W.~A. Bardeen, B.~W. Lee, and R.~E. Shrock, {\it {Phase Transition in the
  Nonlinear $\sigma$ Model in 2 + $\epsilon$ Dimensional Continuum}},  {\em
  Phys. Rev. D} {\bf 14} (1976) 985.

\bibitem{Wilson:1971dc}
K.~G. Wilson and M.~E. Fisher, {\it {Critical exponents in 3.99 dimensions}},
  {\em Phys. Rev. Lett.} {\bf 28} (1972) 240--243.

\bibitem{Wilson:1973jj}
K.~G. Wilson and J.~B. Kogut, {\it {The Renormalization group and the epsilon
  expansion}},  {\em Phys. Rept.} {\bf 12} (1974) 75--199.

\bibitem{Zinn-Justin2007Book}
J.~Zinn-Justin, {\em Phase Transitions and Renormalization Group}.
\newblock Oxford University Press, 07, 2007.

\bibitem{Gell-Mann:1960mvl}
M.~Gell-Mann and M.~Levy, {\it {The axial vector current in beta decay}},  {\em
  Nuovo Cim.} {\bf 16} (1960) 705.

\bibitem{Callan:1985ia}
C.~G. Callan, Jr., D.~Friedan, E.~J. Martinec, and M.~J. Perry, {\it {Strings
  in Background Fields}},  {\em Nucl. Phys. B} {\bf 262} (1985) 593--609.

\bibitem{Osborn:1988hd}
H.~Osborn, {\it {String Theory Effective Actions From Bosonic $\sigma$
  Models}},  {\em Nucl. Phys. B} {\bf 308} (1988) 629--661.

\bibitem{Pelissetto:2000ek}
A.~Pelissetto and E.~Vicari, {\it {Critical phenomena and renormalization-group
  theory}},  {\em Phys. Rept.} {\bf 368} (2002), no.~6 549--727.

\bibitem{Chester:2020iyt}
S.~M. Chester, W.~Landry, J.~Liu, D.~Poland, D.~Simmons-Duffin, N.~Su, and
  A.~Vichi, {\it {Bootstrapping Heisenberg magnets and their cubic
  instability}},  {\em Phys. Rev. D} {\bf 104} (2021), no.~10 105013,
  [\href{http://arxiv.org/abs/2011.14647}{{\tt arXiv:2011.14647}}].

\bibitem{Henriksson:2025vyi}
J.~Henriksson, S.~R. Kousvos, and J.~Roosmale~Nepveu, {\it {EFT meets CFT:
  multiloop renormalization of higher-dimensional operators in general
  {\ensuremath{\phi}}$^{4}$ theories}},  {\em JHEP} {\bf 05} (2025) 005,
  [\href{http://arxiv.org/abs/2511.16740}{{\tt arXiv:2511.16740}}].

\bibitem{Moshe:2003xn}
M.~Moshe and J.~Zinn-Justin, {\it {Quantum field theory in the large N limit: A
  Review}},  {\em Phys. Rept.} {\bf 385} (2003) 69--228,
  [\href{http://arxiv.org/abs/hep-th/0306133}{{\tt hep-th/0306133}}].

\bibitem{Fei:2014yja}
L.~Fei, S.~Giombi, and I.~R. Klebanov, {\it {Critical $O(N)$ models in
  $6-\epsilon$ dimensions}},  {\em Phys. Rev. D} {\bf 90} (2014), no.~2 025018,
  [\href{http://arxiv.org/abs/1404.1094}{{\tt arXiv:1404.1094}}].

\bibitem{Fei:2014xta}
L.~Fei, S.~Giombi, I.~R. Klebanov, and G.~Tarnopolsky, {\it {Three loop
  analysis of the critical O(N) models in 6-\ensuremath{\varepsilon}
  dimensions}},  {\em Phys. Rev. D} {\bf 91} (2015), no.~4 045011,
  [\href{http://arxiv.org/abs/1411.1099}{{\tt arXiv:1411.1099}}].

\bibitem{Henriksson:2022rnm}
J.~Henriksson, {\it {The critical O(N) CFT: Methods and conformal data}},  {\em
  Phys. Rept.} {\bf 1002} (2023) 1--72,
  [\href{http://arxiv.org/abs/2201.09520}{{\tt arXiv:2201.09520}}].

\bibitem{DeCesare:2025ukl}
F.~De~Cesare and S.~Rychkov, {\it {Disturbing News About the $d=2+\epsilon$
  Expansion}},  {\em PTEP} {\bf 2025} (2025), no.~9 093B02,
  [\href{http://arxiv.org/abs/2505.21611}{{\tt arXiv:2505.21611}}].

\bibitem{DeCesare:2026dwm}
F.~De~Cesare and S.~Rychkov, {\it {Disturbing news about the $d=2+\epsilon$
  expansion II. Assessing the recombination scenario}},
  \href{http://arxiv.org/abs/2602.10194}{{\tt arXiv:2602.10194}}.

\bibitem{Brezin:1976ap}
E.~Brezin, J.~Zinn-Justin, and J.~C. Le~Guillou, {\it {Renormalization of the
  Nonlinear Sigma Model in (Two + Epsilon) Dimension}},  {\em Phys. Rev. D}
  {\bf 14} (1976) 2615.

\bibitem{Hikami:1977vr}
S.~Hikami and E.~Brezin, {\it {Three Loop Calculations in the Two-Dimensional
  Nonlinear Sigma Model}},  {\em J. Phys. A} {\bf 11} (1978) 1141--1150.

\bibitem{Brezin:1980ms}
E.~Brezin, S.~Hikami, and J.~Zinn-Justin, {\it {Generalized Nonlinear Sigma
  Models With Gauge Invariance}},  {\em Nucl. Phys. B} {\bf 165} (1980)
  528--544.

\bibitem{Hikami:1980hi}
S.~Hikami, {\it {Three Loop Beta - Functions of Nonlinear Sigma Models on
  Symmetric Spaces}},  {\em Phys. Lett. B} {\bf 98} (1981) 208--210.

\bibitem{Hof:1986mu}
D.~Hof and F.~Wegner, {\it {Calculation of Anomalous Dimensions for the
  Nonlinear Sigma Model}},  {\em Nucl. Phys. B} {\bf 275} (1986) 561--579.

\bibitem{Wegner:1987gu}
F.~Wegner, {\it {Anomalous dimensions for the nonlinear sigma-model in 2 +
  {\ensuremath{\varepsilon}} dimensions (I)}},  {\em Nucl. Phys. B} {\bf 280}
  (1987) 193--209.

\bibitem{Wegner:1987av}
F.~Wegner, {\it {Anomalous dimensions for the nonlinear sigma-model, in 2 +
  {\ensuremath{\varepsilon}} dimensions (II)}},  {\em Nucl. Phys. B} {\bf 280}
  (1987) 210--224.

\bibitem{Bernreuther:1986js}
W.~Bernreuther and F.~J. Wegner, {\it {Four Loop Order Beta Function for
  Two-dimensional Nonlinear $\sigma$ Models}},  {\em Phys. Rev. Lett.} {\bf 57}
  (1986) 1383.

\bibitem{Wegner:1989ss}
F.~Wegner, {\it {Four Loop Order Beta Function of Nonlinear $\sigma$ Models in
  Symmetric Spaces}},  {\em Nucl. Phys. B} {\bf 316} (1989) 663--678.

\bibitem{Belitz:1992fb}
D.~Belitz and S.~Q. Yang, {\it {Scaling functions and equations of state for
  nonlinear sigma models}},  {\em Nucl. Phys. B} {\bf 401} (1993) 548--566.

\bibitem{Caracciolo:1995bc}
S.~Caracciolo and A.~Pelissetto, {\it {Four loop perturbative expansion for the
  lattice N-vector model}},  {\em Nucl. Phys. B} {\bf 455} (1995) 619--647,
  [\href{http://arxiv.org/abs/hep-lat/9510015}{{\tt hep-lat/9510015}}].

\bibitem{Shin:1998bh}
D.-S. Shin, {\it {Correction to four loop RG functions in the two-dimensional
  lattice O(n) sigma model}},  {\em Nucl. Phys. B} {\bf 546} (1999) 669--690,
  [\href{http://arxiv.org/abs/hep-lat/9810025}{{\tt hep-lat/9810025}}].

\bibitem{Alles:1999fh}
B.~Alles, S.~Caracciolo, A.~Pelissetto, and M.~Pepe, {\it {Four-loop
  contributions to long distance quantities in the two-dimensional nonlinear
  sigma model on a square lattice: Revised numerical estimates}},  {\em Nucl.
  Phys. B} {\bf 562} (1999) 581--582,
  [\href{http://arxiv.org/abs/hep-lat/9906014}{{\tt hep-lat/9906014}}].

\bibitem{Caracciolo:2000td}
S.~Caracciolo, A.~Montanari, and A.~Pelissetto, {\it {Operator product
  expansion on the lattice: A Numerical test in the two-dimensional nonlinear
  sigma model}},  {\em JHEP} {\bf 09} (2000) 045,
  [\href{http://arxiv.org/abs/hep-lat/0007044}{{\tt hep-lat/0007044}}].

\bibitem{Veretin:2013bua}
O.~Veretin, {\it {Analytical results for the four-loop RG functions in the 2D
  non-linear O(n) $\sigma$-model on the lattice}},  {\em Phys. Part. Nucl.}
  {\bf 44} (2013) 573--576, [\href{http://arxiv.org/abs/1306.2771}{{\tt
  arXiv:1306.2771}}].

\bibitem{Misiak:1994zw}
M.~Misiak and M.~Munz, {\it {Two loop mixing of dimension five flavor changing
  operators}},  {\em Phys. Lett. B} {\bf 344} (1995) 308--318,
  [\href{http://arxiv.org/abs/hep-ph/9409454}{{\tt hep-ph/9409454}}].

\bibitem{Chetyrkin:1997fm}
K.~G. Chetyrkin, M.~Misiak, and M.~Munz, {\it {Beta functions and anomalous
  dimensions up to three loops}},  {\em Nucl. Phys. B} {\bf 518} (1998)
  473--494, [\href{http://arxiv.org/abs/hep-ph/9711266}{{\tt hep-ph/9711266}}].

\bibitem{Liu:2017jxz}
X.~Liu, Y.-Q. Ma, and C.-Y. Wang, {\it {A Systematic and Efficient Method to
  Compute Multi-loop Master Integrals}},  {\em Phys. Lett. B} {\bf 779} (2018)
  353--357, [\href{http://arxiv.org/abs/1711.09572}{{\tt arXiv:1711.09572}}].

\bibitem{Liu:2021wks}
X.~Liu and Y.-Q. Ma, {\it {Multiloop corrections for collider processes using
  auxiliary mass flow}},  {\em Phys. Rev. D} {\bf 105} (2022), no.~5 L051503,
  [\href{http://arxiv.org/abs/2107.01864}{{\tt arXiv:2107.01864}}].

\bibitem{Liu:2022tji}
Z.-F. Liu and Y.-Q. Ma, {\it {Automatic computation of Feynman integrals
  containing linear propagators via auxiliary mass flow}},  {\em Phys. Rev. D}
  {\bf 105} (2022), no.~7 074003, [\href{http://arxiv.org/abs/2201.11636}{{\tt
  arXiv:2201.11636}}].

\bibitem{Liu:2022mfb}
Z.-F. Liu and Y.-Q. Ma, {\it {Determining Feynman Integrals with Only Input
  from Linear Algebra}},  {\em Phys. Rev. Lett.} {\bf 129} (2022), no.~22
  222001, [\href{http://arxiv.org/abs/2201.11637}{{\tt arXiv:2201.11637}}].

\bibitem{Liu:2022chg}
X.~Liu and Y.-Q. Ma, {\it {AMFlow: A Mathematica package for Feynman integrals
  computation via auxiliary mass flow}},  {\em Comput. Phys. Commun.} {\bf 283}
  (2023) 108565, [\href{http://arxiv.org/abs/2201.11669}{{\tt
  arXiv:2201.11669}}].

\bibitem{Huang:2026rjb}
R.-J. Huang, X.~Liu, and Y.-Q. Ma, {\it {AMFlow 2.0: significant algorithmic
  and software improvements for Feynman integral evaluation}},
  \href{http://arxiv.org/abs/2607.08477}{{\tt arXiv:2607.08477}}.

\bibitem{tHooft:1973mfk}
G.~'t~Hooft, {\it {Dimensional regularization and the renormalization group}},
  {\em Nucl. Phys. B} {\bf 61} (1973) 455--468.

\bibitem{Brezin:1976an}
E.~Brezin, J.~Zinn-Justin, and J.~C. Le~Guillou, {\it {Anomalous Dimensions of
  Composite Operators Near Two-Dimensions for Ferromagnets with O(n)
  Symmetry}},  {\em Phys. Rev. B} {\bf 14} (1976) 4976.

\bibitem{Zinn:2021QFT}
J.~Zinn-Justin, {\em {Quantum Field Theory and Critical Phenomena: Fifth
  Edition}}.
\newblock Oxford University Press, 04, 2021.

\bibitem{Luthe:2015ngq}
T.~Luthe, {\em {Fully massive vacuum integrals at 5 loops}}.
\newblock PhD thesis, Bielefeld U., 2015.

\bibitem{Laporta:2002pg}
S.~Laporta, {\it {High precision epsilon expansions of massive four loop vacuum
  bubbles}},  {\em Phys. Lett. B} {\bf 549} (2002) 115--122,
  [\href{http://arxiv.org/abs/hep-ph/0210336}{{\tt hep-ph/0210336}}].

\bibitem{Schroder:2003kb}
Y.~Schroder and A.~Vuorinen, {\it {High precision evaluation of four loop
  vacuum bubbles in three-dimensions}},
  \href{http://arxiv.org/abs/hep-ph/0311323}{{\tt hep-ph/0311323}}.

\bibitem{Moller:2012dop}
J.~M{\"o}ller, {\em {Fully Massive Tadpoles at 5-loop: Reduction and Difference
  Equations}}.
\newblock PhD thesis, Bielefeld U., 2012.

\bibitem{Smirnov:2019qkx}
A.~V. Smirnov and F.~S. Chukharev, {\it {FIRE6: Feynman Integral REduction with
  modular arithmetic}},  {\em Comput. Phys. Commun.} {\bf 247} (2020) 106877,
  [\href{http://arxiv.org/abs/1901.07808}{{\tt arXiv:1901.07808}}].

\bibitem{Huang:2024hsn}
R.~Huang, Q.~Jin, and Y.~Li, {\it {From operator product expansion to anomalous
  dimensions}},  {\em JHEP} {\bf 06} (2025) 135,
  [\href{http://arxiv.org/abs/2410.03283}{{\tt arXiv:2410.03283}}].

\bibitem{Ferguson1992}
D.~H.~B. Helaman R. P.~Ferguson, {\it A polynomial time, numerically stable
  integer relation algorithm},  techreport RNR-91-032, July, 1992.

\bibitem{Ferguson1999}
S.~A. Helaman R. P.~Ferguson, David H.~Bailey, {\it Analysis of pslq, an
  integer relation finding algorithm},  {\em Math. Comp.} {\bf 68} (1999)
  351--369.

\bibitem{Acres2021}
K.~Acres and D.~Broadhurst, {\it {Empirical Determinations of Feynman Integrals
  Using Integer Relation Algorithms}},  in {\em {Antidifferentiation and the
  Calculation of Feynman Amplitudes}}, 3, 2021.
\newblock \href{http://arxiv.org/abs/2103.06345}{{\tt arXiv:2103.06345}}.

\bibitem{Vasiliev:1981dg}
A.~N. Vasiliev, Y.~M. Pismak, and Y.~R. Khonkonen, {\it {1/$N$ Expansion:
  Calculation of the Exponents $\eta$ and Nu in the Order 1/$N^2$ for Arbitrary
  Number of Dimensions}},  {\em Theor. Math. Phys.} {\bf 47} (1981) 465--475.

\bibitem{Vasiliev:1982dc}
A.~N. Vasiliev, Y.~M. Pismak, and Y.~R. Khonkonen, {\it {1/N expansion:
  calculation of the exponent $\eta$ in the order 1/$N^3$ by the conformal
  bootstrap method}},  {\em Theor. Math. Phys.} {\bf 50} (1982) 127--134.

\bibitem{Lang:1990re}
K.~Lang and W.~Ruhl, {\it {Anomalous dimensions of tensor fields of arbitrary
  rank for critical nonlinear O(N) sigma models at 2 {\ensuremath{<}} d
  {\ensuremath{<}} 4 to first order in 1/N}},  {\em Z. Phys. C} {\bf 51} (1991)
  127--132.

\bibitem{Vasiliev:1993ux}
A.~N. Vasiliev and A.~S. Stepanenko, {\it {A Method of calculating the critical
  dimensions of composite operators in the massless nonlinear sigma model}},
  {\em Theor. Math. Phys.} {\bf 95} (1993) 471--481.

\bibitem{Derkachov:1997ch}
S.~E. Derkachov and A.~N. Manashov, {\it {The Simple scheme for the calculation
  of the anomalous dimensions of composite operators in the 1/N expansion}},
  {\em Nucl. Phys. B} {\bf 522} (1998) 301--320,
  [\href{http://arxiv.org/abs/hep-th/9710015}{{\tt hep-th/9710015}}].

\bibitem{Jin:2022nqq}
Q.~Jin and Y.~Li, {\it {Five-loop anomalous dimensions of
  \ensuremath{\phi}$^{Q}$ operators in a scalar theory with O(N) symmetry}},
  {\em JHEP} {\bf 10} (2022) 084, [\href{http://arxiv.org/abs/2205.02535}{{\tt
  arXiv:2205.02535}}].

\bibitem{Kosterlitz:1973}
J.~M. Kosterlitz and D.~J. Thouless, {\it Ordering, metastability and phase
  transitions in two-dimensional systems},  {\em Journal of Physics C: Solid
  State Physics} {\bf 6} (apr, 1973) 1181.

\bibitem{Kleinert:2001ax}
H.~Kleinert and V.~Schulte-Frohlinde, {\em Critical Properties of
  Phi4-Theories}.
\newblock WORLD SCIENTIFIC, 2001.

\bibitem{Hamprecht:2003vh}
B.~Hamprecht and H.~Kleinert, {\it {Dependence of variational perturbation
  expansions on strong coupling behavior: Inapplicability of delta expansion to
  field theory}},  {\em Phys. Rev. D} {\bf 68} (2003) 065001,
  [\href{http://arxiv.org/abs/hep-th/0302116}{{\tt hep-th/0302116}}].

\bibitem{Derkachov:1997gc}
S.~E. Derkachov and A.~N. Manashov, {\it {On the stability problem in the O(N)
  nonlinear sigma model}},  {\em Phys. Rev. Lett.} {\bf 79} (1997) 1423--1427,
  [\href{http://arxiv.org/abs/hep-th/9705020}{{\tt hep-th/9705020}}].

\bibitem{Manashov:2017xtt}
A.~N. Manashov, E.~D. Skvortsov, and M.~Strohmaier, {\it {Higher spin currents
  in the critical $O(N$) vector model at $1/N^{2}$}},  {\em JHEP} {\bf 08}
  (2017) 106, [\href{http://arxiv.org/abs/1706.09256}{{\tt arXiv:1706.09256}}].

\end{thebibliography}\endgroup

\end{document}